\documentclass[11pt,twoside,a4paper,cmspaper,final,collab]{cms-tdr}
\def\svnVersion{bd07c9d-D}\def\svnDate{2026/12/09}\def\cmsCernNoTag{CERN-EP-2026-278}\def\cmsCernDate{\today}\def\cmsMessage{Submitted to the Journal of High Energy Physics}
\begin{document}\cmsNoteHeader{TOP-24-006}

\newcolumntype{Y}{>{\centering\arraybackslash}X}
\newlength\cmsTabSkip\setlength{\cmsTabSkip}{1ex}
\renewcommand{\MET}{\ptmiss}

\newcommand{\fb}{\mbox{\ensuremath{\,\text{fb}}}\xspace}
\newcommand{\tttw}{\ensuremath{\PQt\PQt\PQt\PW}\xspace}
\newcommand{\tttj}{\ensuremath{\PQt\PQt\PQt\PQq}\xspace}
\newcommand{\ttt}{\ensuremath{\PQt\PQt\PQt}\xspace}
\newcommand{\tttt}{\ensuremath{\ttbar\ttbar}\xspace}
\newcommand{\tth}{\ensuremath{\PQt\PQt\PH}\xspace}
\newcommand{\ttz}{\ensuremath{\PQt\PQt\PZ}\xspace}
\newcommand{\ttw}{\ensuremath{\PQt\PQt\PW}\xspace}
\newcommand{\nj}{\ensuremath{N_\mathrm{j}}\xspace}
\newcommand{\nb}{\ensuremath{N_{\PQb}}\xspace}

\cmsNoteHeader{TOP-24-006}

\title{Search for three top quark production in single-lepton, same-sign dilepton, and multilepton final states in proton-proton collisions at \texorpdfstring{$\sqrt{s}=13\TeV$}{sqrt(s) = 13 TeV}}

\author[wisc]{Kevin Black}
\author[wisc]{Tulika Bose}
\author[brown]{Ulrich Heintz}
\author[brown]{Daniel Li}
\author[brown]{Meenakshi Narain}
\author[wisc]{Deborah Pinna}
\author[wisc]{Dylan Teague}

\date{\today}

\abstract{
A search for the standard model production of three top quarks is presented. The data analyzed were collected with the CMS detector at the CERN LHC in proton-proton collisions at a center-of-mass energy of 13\TeV and correspond to an integrated luminosity of 138\fbinv. Selected events are required to contain jets and either one lepton (electron or muon), two same-sign charged leptons, or at least three leptons. Multivariate techniques are employed to take full advantage of kinematic differences between the signal and the major background. With this analysis, the first LHC result specifically targeting triple top quark production is provided. No significant deviations with respect to the background-only hypothesis are observed. An upper limit of 26\fb is set on the signal cross section at 95\% confidence level.}

\hypersetup{%
  pdfauthor={CMS Collaboration},%
  pdftitle={Search for three top quark production in single-lepton, same-sign dilepton, and multilepton final states in proton-proton collisions at sqrt(s) = 13 TeV},%
  pdfsubject={CMS},%
  pdfkeywords={CMS, top quark}
}

\maketitle

\section{Introduction}
\label{section: introduction}

The production of three top quarks (\ttt) in association with a \PW boson (\tttw) or with a light-flavor or bottom quark (\tttj) is a rare process predicted by the standard model (SM). 
It has a lower cross section than four top quark (\tttt) production, which was observed by the ATLAS~\cite{epjc.83.496} and CMS~\cite{plb.847.138290} Collaborations in 2023. This is due to the production of an odd number of top quarks requiring weak interactions, and the production is further limited by having only flavor-changing charged currents at leading order (LO) since flavor-changing neutral currents are forbidden at LO and strongly suppressed at next-to-LO (NLO) by the Glashow--Iliopoulos--Maiani mechanism~\cite{prd.2.1285,arxiv.1303.6154}.

The inclusive ($\tttw{+}\tttj$) SM three top quark production cross section calculated at NLO in quantum chromodynamics (QCD) is 2.05\fb~\cite{Durieux:2026kus}. The uncertainty at NLO due to variations of the renormalization and factorization factors corresponds to $\pm0.20\fb$, while the uncertainty due to the parton distribution functions is $\pm0.11\fb$.
Neither of the two three top quark production modes has been observed to date. A dedicated search for this process could confirm the SM predictions or, in case of discrepancies, provide an indication of physics beyond the SM~\cite{plb.687.1,prd.100.055035,npb.958.115141}. Throughout this paper, ``ttt'' is used as shorthand for the production of three top-type quarks, which include one or two top antiquarks.

\begin{figure}[!hp]
    \centering
    \includegraphics[width=0.3\textwidth]{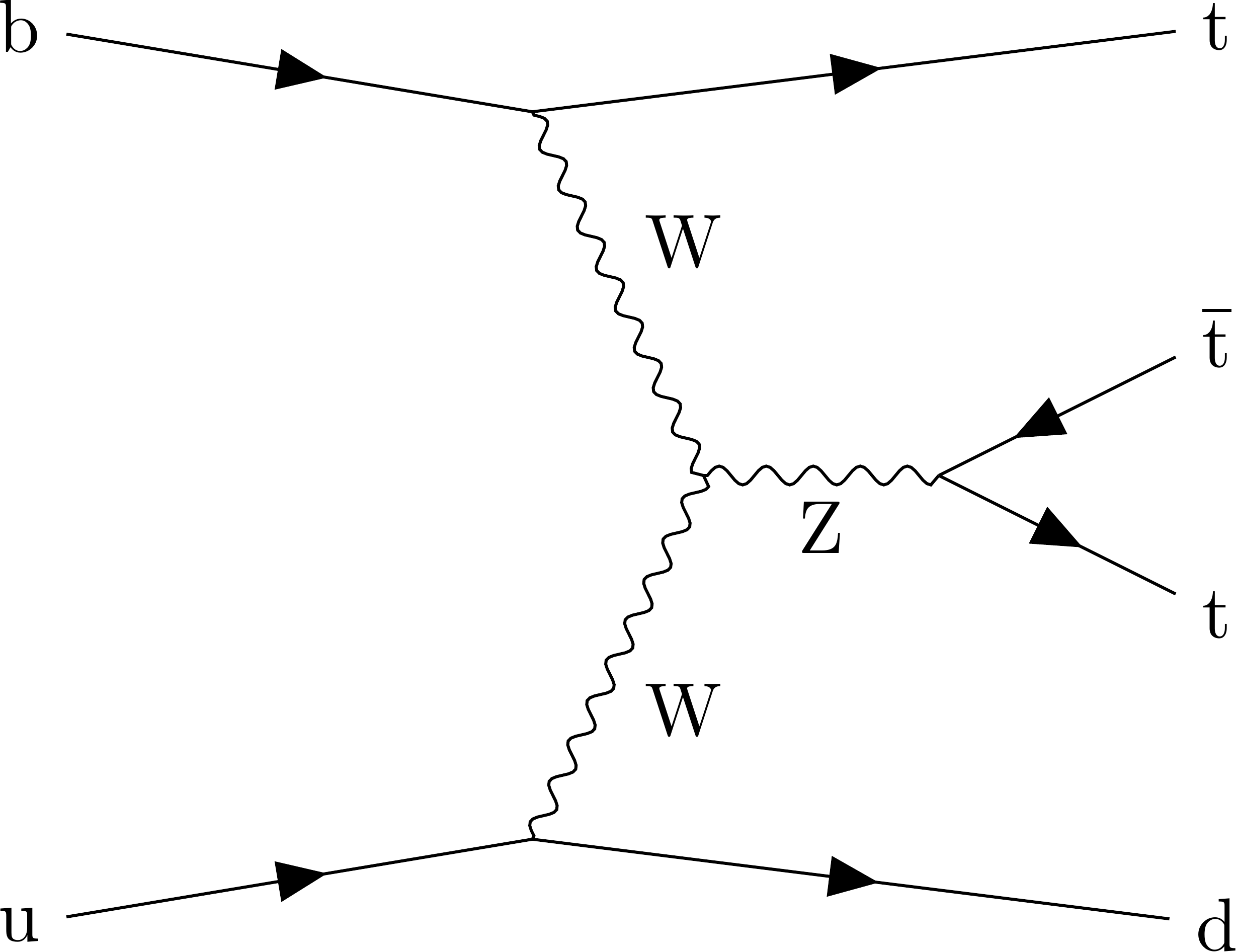}\hfill
    \includegraphics[width=0.3\textwidth]{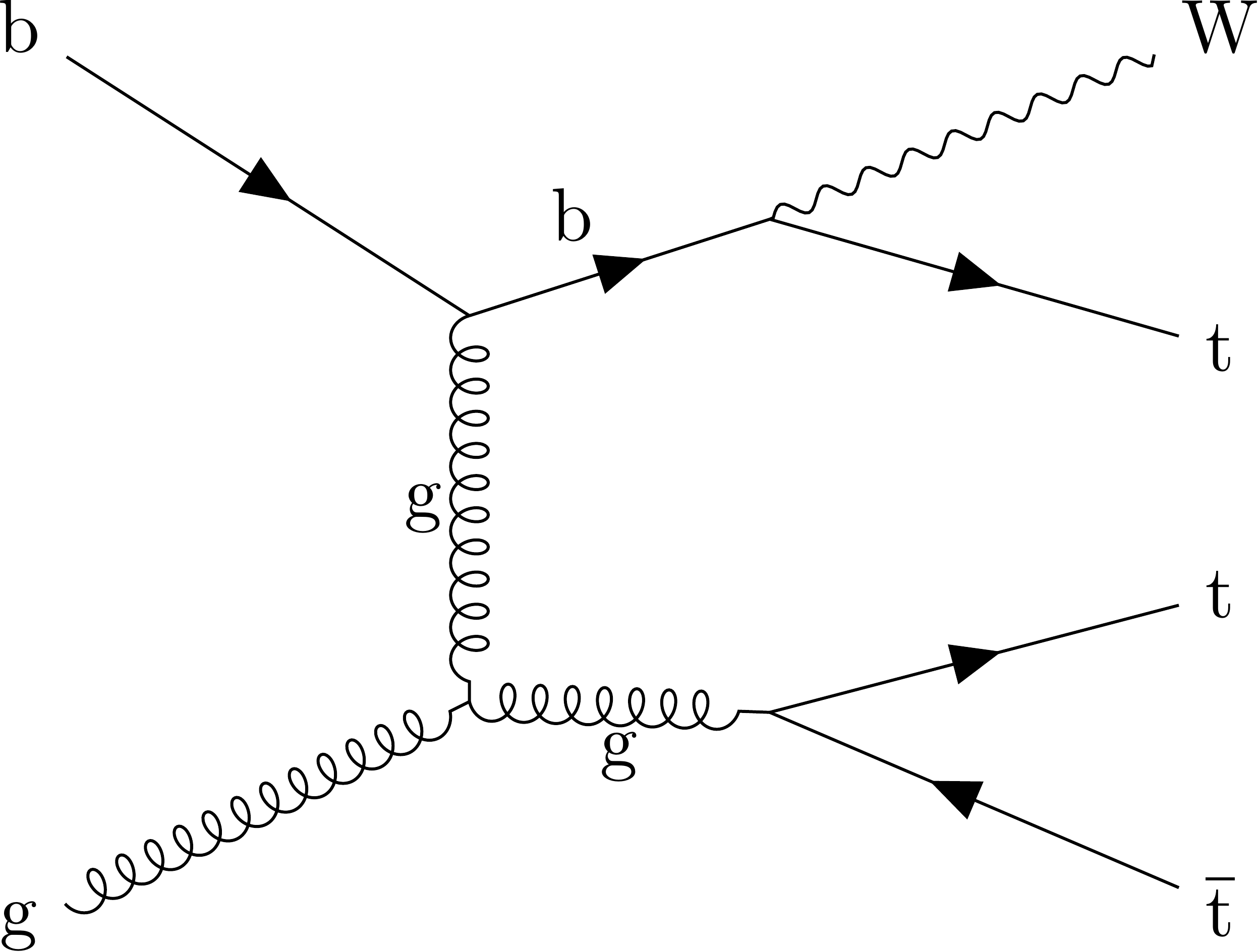}\hfill
    \includegraphics[width=0.3\textwidth]{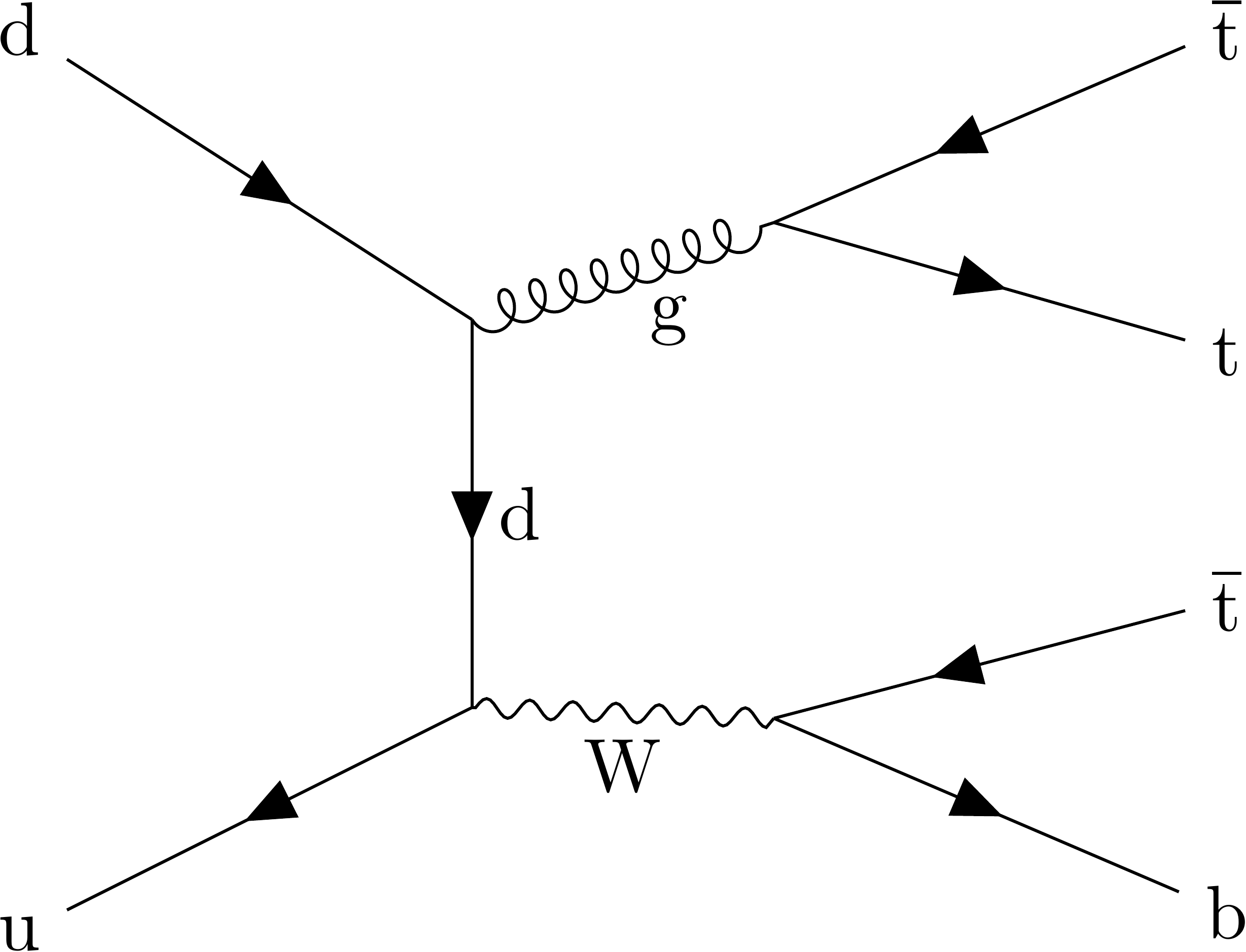}    
    \caption{Principal Feynman diagrams at LO for SM three top quark production in the $t$ channel (left), in association with a \PW boson (center), and via the $s$ channel (right).}
    \label{fig: sm three top feynman}
\end{figure}

This article presents the first dedicated search for \ttt production at the CERN LHC. The analysis is performed using the data collected with the CMS detector~\cite{CMS:2008xjf,CMS:2023gfb} in proton-proton (pp) collisions at a center-of-mass energy of 13\TeV, corresponding to an integrated luminosity of 138\fbinv. Representative LO Feynman diagrams for SM \ttt production are shown in Fig.~\ref{fig: sm three top feynman}. In this article, single-lepton (SL), same-sign dilepton (SSDL), and multilepton (ML) final states are analyzed.

The search strategy is optimized separately for the SL final state, and for the SSDL and ML final states. The SL final-state background is dominated by top quark pair production (\ttbar); and the SL category utilizes multivariate (MVA) techniques in three stages: first, a neural network is used to identify jet triplets consistent with the hadronic decay of a top quark (referred to as resolved top quarks), as described in more detail in Section~\ref{section:reconstruction}; second, a classification neural network is trained to reject the dominant \ttbar background; third, a regression neural network performs a background modeling correction based on control samples in data, applied to simulated \ttbar events. The SSDL and ML final states remove \ttbar events effectively through their lepton requirements: the SSDL category requires two same-sign prompt leptons, while the ML category requires at least three prompt leptons. A residual background contribution arises from charge misidentification and nonprompt or misidentified leptons. The SSDL/ML category also utilizes MVA techniques to primarily discriminate between \ttt events and these backgrounds. Both categories use shared lepton reconstruction and identification definitions, and are combined in a simultaneous binned likelihood fit to extract the \ttt production cross section from data.

The paper is organized as follows: a brief introduction of the CMS detector and event reconstruction is given in Section~\ref{section:reconstruction}, followed by a description of the data and simulated samples in Section~\ref{section: samples}. The event selection is presented in Section~\ref{section:selection}, while Section~\ref{section:uncertainties} is dedicated to the treatment of experimental and theoretical systematic uncertainties. The signal extraction methodology and the results obtained are discussed in Section~\ref{section:results}. The paper is summarized in Section~\ref{section:summary}. Tabulated results are provided in the HEPData record for this analysis~\cite{hepdata}.

\section{The CMS detector and event reconstruction}
\label{section:reconstruction}

The CMS apparatus~\cite{CMS:2008xjf,CMS:2023gfb} is a multipurpose, nearly hermetic detector, designed to trigger on~\cite{CMS:2020cmk,CMS:2016ngn,CMS:2024aqx} and identify electrons, muons, photons, and (charged and neutral) hadrons~\cite{CMS:2020uim,CMS:2018rym,CMS:2014pgm}. Its central feature is a superconducting solenoid of 6\unit{m} internal diameter, providing a magnetic field of 3.8\unit{T}. Within the solenoid volume are a silicon pixel and strip tracker, a lead tungstate crystal electromagnetic calorimeter (ECAL), and a brass and scintillator hadron calorimeter (HCAL), each composed of a barrel and two endcap sections. Forward calorimeters extend the pseudorapidity ($\eta$) coverage provided by the barrel and endcap detectors. More detailed descriptions of the CMS detector, together with a definition of the coordinate system used and the relevant kinematic variables, can be found in Refs.~\cite{CMS:2008xjf,CMS:2023gfb}.

A particle-flow (PF) algorithm~\cite{Sirunyan:2017ulk} aims to reconstruct and identify each individual particle in an event, with an optimized combination of information from the various elements of the CMS detector. The energy of photons is obtained from the ECAL measurement. The energy of an electron is determined from a combination of the electron momentum at the primary interaction vertex as determined by the tracker, the energy of the corresponding ECAL cluster, and the energy sum of all bremsstrahlung photons spatially compatible with originating from the electron track. The energy of a muon is obtained from the curvature of the corresponding track. The energy of a charged hadron is determined from a combination of the momentum measured in the tracker and the matching ECAL and HCAL energy deposits, corrected for the response function of the calorimeters to hadronic showers. Finally, the energy of neutral hadrons is obtained from the corresponding corrected ECAL and HCAL energies.

For each event, hadronic jets are clustered from these reconstructed particles using the infrared- and collinear-safe anti-\kt algorithm~\cite{Cacciari:2008gp, Cacciari:2011ma} with a distance parameter of 0.4. Jet momentum is determined as the vectorial sum of all particle momenta in the jet, and is found from simulation to be, on average, within 5 to 10\% of the true momentum over the entire transverse momentum (\pt) spectrum and detector acceptance. Additional pp interactions in the same or adjacent bunch crossings (pileup) can contribute additional tracks and calorimetric energy depositions to the jet momentum. To mitigate this effect, charged particles identified to be originating from pileup vertices are discarded and an offset correction is applied to account for remaining contributions. Jet energy corrections are derived from simulation to bring the measured response of jets to that of particle-level jets on average. In situ measurements of the momentum balance in dijet, $\text{photon} + \text{jet}$, $\PZ + \text{jet}$, and events composed uniquely of jets produced through the strong interaction (QCD multijet events) are used to account for any residual differences in the jet energy scale between data and simulation~\cite{CMS:2016lmd}. The jet energy resolution amounts typically to 15--20\% at 30\GeV, 10\% at 100\GeV, and 5\% at 1\TeV~\cite{CMS:2016lmd}. Additional selection criteria are applied to each jet to remove jets potentially dominated by anomalous contributions from various subdetector components or reconstruction failures.

The missing transverse momentum vector \ptvecmiss is computed as the negative vector sum of the transverse momenta of all the PF candidates in an event, and its magnitude is denoted by \ptmiss~\cite{CMS:2019ctu}. The \ptvecmiss is modified to account for corrections to the energy scale of the reconstructed jets in the event. The \ptvecmiss is computed from the PF candidates weighted by their probability to originate from the primary interaction vertex. The primary vertex is taken to be the vertex corresponding to the hardest scattering in the event, evaluated using tracking information alone, as described in Section~9.4.1 of Ref.~\cite{CMS-TDR-15-02}.

The relevant physics objects for this analysis include electrons, muons, jets, and \ptmiss. In addition to the online trigger kinematic selections applied to electrons and muons, isolation and MVA identification requirements are imposed to ensure both a high selection efficiency for prompt leptons and a low acceptance for nonprompt leptons~\cite{CMS:2020uim,CMS:2018rym,CMS:2014pgm}.

The lepton isolation and identification criteria are shared by the SL and SSDL/ML categories. The isolation definition uses a \pt-dependent cone radius~\cite{Rehermann:2010vq} that imposes tighter proximity restrictions with increasing lepton \pt, thereby increasing the purity of the prompt-lepton selection at higher \pt. Additionally, a requirement of $\Delta{R}=\sqrt{(\Delta\eta)^2+(\Delta\phi)^2}>0.4$ between any reconstructed jet and lepton is included to reject nonprompt leptons. A boosted decision tree (BDT) discriminant score is used to classify the quality of reconstructed electrons, whereas muons are selected using requirements on their kinematic and quality variables~\cite{CMS:2020uim, CMS-DP-2020-021, CMS:2015xaf, CMS:2018rym}.
Two working points for electrons are defined based on the score: a ``loose'' MVA working point, as well as a ``tight'' MVA working point with lower nonprompt-lepton acceptance. These correspond to 98\% and 80\% efficiencies, respectively. In the SL and SSDL/ML categories, signal leptons are required to have $\pt>20\GeV$, meet the isolation requirements, and pass the tight MVA identification requirements. The loose leptons must pass a $\pt>15\GeV$ threshold and are used to veto events in the SL category if an event has a tight lepton and additional loose leptons to avoid overlap with dilepton events used in the SSDL/ML channel. The SSDL/ML category applies a second lepton purity requirement to the electrons and muons based on a BDT trained on prompt- versus nonprompt-lepton events~\cite{tthMVA_paper}. In the SSDL/ML category, leptons are defined as ``misidentified'' if they pass all other tight lepton criteria but fail the requirement imposed on the prompt-vs-nonprompt BDT score, and as tight if they pass the requirement. The misidentified leptons are used to estimate the nonprompt-lepton background. Additionally, both tight and misidentified electrons are required to have a charge sign reconstructed consistently by three alternative algorithms that exploit the track curvature. The tight electrons are used in a method estimating the background directly from the data for modeling the opposite-sign dilepton events erroneously reconstructed as same-sign. Both data-driven methods are described in more detail in Section~\ref{section: strategy SSDL ML}.

Jets are identified in the SL category if they pass the pileup jet identification criteria defined in Ref.~\cite{2003.00503} and have $\pt>30\GeV$ and $\abs{\eta}<2.4$. In the SSDL/ML category, the jet \pt threshold is lowered to 25\GeV. One jet flavor tagging algorithm is used to identify jets initiated by bottom quarks (\PQb jets), while an MVA reconstruction is employed to identify resolved top quarks. Jets not tagged as \PQb jets or used in the resolved top quark reconstruction are treated as light-flavor or gluon (``light'') jets. The \PQb tagging algorithm used in both the SL and SSDL/ML channels is the \textsc{DeepJet} algorithm~\cite{joi.15.12}, which is trained to identify \PQb-tagged jets containing one \PQb hadron, two or more \PQb hadrons, or \PQb hadrons that decayed into (nonprompt) leptons. A working point corresponding to 80\% \PQb tagging efficiency in \ttbar events is used. A deep neural network (DNN) is trained to identify jet triplets consistent with hadronically decaying resolved top quarks. All jets passing the baseline event-selection requirements described above are valid candidates for the jet triplet combination.

The network is trained using generator-level triplet matching in simulated \ttbar samples as signal and jet triplets in simulated samples of QCD multijet events as background. However, for a jet triplet combination to be considered, the jets must have $\pt>20$, 30, and 40\GeV, respectively, each jet must have $\Delta{R}<\pi$ with respect to the direction of the total summed momentum of the three jets, and the jet triplet invariant mass must be between 100 and 250\GeV. A jet triplet combination is considered tagged if the DNN score is above a threshold corresponding to a 1\% mistag rate for simulated QCD background triplets and a 20\% efficiency rate for simulated top quark signal triplets. An event can have multiple resolved top quarks, but the corresponding jets must be unique to each resolved top quark. The first reconstructed resolved top quark is defined as the jet triplet with the highest tagger score, the second reconstructed resolved top quark is the unique jet triplet with the next-highest tagger score, and so forth for all remaining unique jet triplets passing the tagger score threshold.

The SL category uses an event-level preselection requiring the presence of exactly one tight lepton with $\pt>20\GeV$ without any additional loose leptons, four or more jets, of which at least one must be \PQb tagged, a scalar jet \pt sum of $\HT>450~(500)\GeV$ in 2016 (2017 and 2018), and $\MET>20\GeV$.
The SSDL/ML preselection requires the presence of at least two same-sign leptons, which may be either tight or misidentified, and the \pt-leading lepton to have $\pt > 25\GeV$, as well as the presence of one or more \PQb-tagged jets.
Additionally, minimum thresholds of $\HT>250\GeV$ and $\MET>50\GeV$ are imposed, and the reconstructed same-flavor opposite-sign dilepton invariant mass must satisfy $m^{\text{reco}}_{\Pell\Pell}>12\GeV$ and must lie outside the window $76 < m^{\text{reco}}_{\Pell\Pell} < 106\GeV$. These criteria reject events with leptons originating from low-mass hadronic resonances or \PZ boson decays. In the SSDL/ML category, events with three or more same-sign leptons are rejected because this topology is not allowed in the SM three top quark events. The ML category therefore includes events with three or four leptons in the final state. Events with misidentified leptons are used in a control region (CR), whereas events containing only tight leptons are used for the signal extraction, as described in more detail in Section~\ref{section: strategy SSDL ML}. 

\section{Data and simulated samples}
\label{section: samples}

The data recorded with the CMS detector from 2016 to 2018 in pp collisions at $\sqrt{s}=13\TeV$ correspond to an integrated luminosity of 138\fbinv. During each data-taking period, a set of triggers targeting the final-state signatures of interest was defined. In particular, this analysis uses events collected using single-lepton (\Pe and \PGm) and dilepton ($\Pe\Pe$, $\PGm\PGm$, and $\Pe\PGm$) triggers.

The single-electron trigger, used in both the SL and SSDL/ML channels, targets events containing an electron with $\pt>32\GeV$ in the region $\abs{\eta}<2.1$ (2.5) for the 2016 (2017 and 2018) data set. The single-muon trigger, used in both the SL and SSDL/ML channels, selects events with a muon with $\pt > 24$~(27)\GeV in the region $\abs{\eta}<2.4$ for the 2016 and 2018 (2017) data sets. The SL category further includes a cross trigger that selects events with an electron or muon with $\pt>15\GeV$ and $\HT>350\GeV$, where the \HT is defined as the scalar \pt sum of all reconstructed jets in the event that have $\pt>30\GeV$ and $\abs{\eta}<2.4$. This additional trigger extends the signal phase space by lowering the lepton \pt threshold, while limiting background events via the \HT restriction.
The dilepton triggers used in the SSDL/ML channel select events with a leading electron (muon) with $\pt>23~(17)\GeV$ and a subleading electron (muon) with $\pt>12~(8)\GeV$. The inclusion of the SL triggers for the SSDL/ML channel results in a 10\% increase of the overall trigger efficiency.

Monte Carlo (MC) simulated samples of the main SM backgrounds and of the signal processes are used to optimize the event selection and to improve the background estimation. Signal samples of three top quark events are simulated at NLO using \MGvATNLO~v3.4.1~\cite{jhep.2013.3,jhep.2014.7} with the five-flavor scheme and overlap removal (DR1)~\cite{Frixione:2008yi} with the \tttt process.
The cross section for the \ttt process is 2.05\fb at NLO in QCD, while for \tttt events a cross section of $13.4^{+1.0}_{-1.8}\fb$ at NLO(QCD+EW)+NLL$'$ accuracy is used~\cite{vanBeekveld:2022hty}. The overlap between the two processes, which arises at NLO through real-emission diagrams, is handled by the DR1 scheme mentioned above.
Simulated events of \ttbar production, single top quark processes ($t$, $s$, and $\PQt\PW$ channels), and the associated production of \ttbar and a Higgs boson (\tth) are generated at NLO in QCD using the \POWHEG~v2.0~\cite{jhep.2004.11,jhep.2007.11,jhep.2010.6} event generator.
Samples of \PZ and \PW boson production are generated using LO predictions with up to four extra partons in the matrix element calculations, using \MGvATNLO with the MLM prescription~\cite{Mangano:2006rw} for matching jets from the matrix element calculations to those from the parton shower. The samples of four top quark production and \ttbar production in association with a \PW or \PZ boson (\ttw or \ttz) plus a possible additional parton are generated based on the NLO matrix element calculations implemented in \MGvATNLO and the FxFx~\cite{jhep.2012.12} prescription to merge multiparton processes. Other processes with a smaller contribution, such as diboson production, are generated at NLO with either \MGvATNLO using the FxFx matching or with \POWHEG v2.0.
In the SSDL/ML category, additional simulated samples are used to measure the nonprompt-lepton background and charge-misidentification background, as described in Section~\ref{section: strategy SSDL ML}. The nonprompt-lepton background measurement utilizes samples of QCD multijet events, which are simulated using \PYTHIA 8 and enriched with nonprompt electrons and muons. The charge-misidentification background measurement uses the diboson, \PZ boson, and \ttbar simulated samples described above. All background samples are normalized using the most accurate cross section calculations available, which generally incorporate NLO, \eg, for the background of \ttbar produced in association with a boson, or next-to-NLO accuracy, \eg, for \ttbar production.

The initial-state partons are modeled with the NNPDF 3.1 next-to-NLO~\cite{NNPDF:2017mvq} parton distribution functions (PDFs). Parton showering and hadronization are handled by \PYTHIA 8.240~\cite{cpc.191.159} using the \textsc{CP5} tune~\cite{CMS:2019csb}. All signal and background samples are processed using \GEANTfour~\cite{Agostinelli:2002hh} to provide a full simulation of the CMS detector, including the simulation of the triggers. The effects of pileup are included in all simulated samples. To match the simulated distribution of genuine pileup interactions with the one observed in data, a reweighting procedure is implemented. Correction factors are derived and applied to the simulated samples to match the trigger efficiencies measured in data. Additional corrections are applied to cover residual differences between data and simulation that arise from the lepton identification and reconstruction efficiencies, as well as from \PQb tagging efficiencies.

\section{Event selection}
\label{section:selection}
\subsection{Single-lepton final state}
\label{section: strategy SL}

In the SL channels, flavor tagging algorithms and jet kinematic selections are employed to distinguish top quark processes from multijet and electroweak (EW) processes. The event topology and kinematic properties of jets can appear similar between multijet and top quark events, particularly when jets are misreconstructed or mistagged. 

After the preselection, the SL channel is split into different regions based on the number of jets ($\nj$) and \PQb-tagged jets ($\nb$). The SR contains events with $\nj\geq6$ and $\nb\geq2$. A corresponding CR is defined by $\nj\geq4$ and $\nb\geq1$, excluding the SR,  and used to estimate the background in the SR from the data. For the background estimation, the CR is further split into five subregions based on \nj and \nb. A region with $4\leq\nj\leq5$ is also used to validate the agreement between data and simulation for the classifier DNN score used in the likelihood fit to extract the signal. Each background-estimation CR is further divided based on the number of reconstructed resolved hadronic-only top (HOT) quarks $N_{\text{HOT}}$ into events with $N_{\text{HOT}}=0$ or $N_{\text{HOT}}\geq1$. The dominant background in the SL final state is \ttbar, which constitutes nearly 90\% of the background yield after the preselection. In the CR, the \ttbar background makes up almost 99\% of the total SM background yield. The multiplicity of the reconstructed resolved top quarks helps to further distinguish three top quark events from \ttbar events since the top quarks in \ttbar events tend to be more Lorentz-boosted whereas three top quark events will typically have at least one resolved top quark candidate.

The dominant \ttbar background is poorly modeled by simulation at the high jet and \PQb-jet multiplicities required in the SL SR, where the events populating this region require several additional radiated jets whose modeling carries large theoretical uncertainties.
To mitigate this, a DNN is trained~\cite{chollet2015keras, tensorflow} on a set of 30 MVA input variables to discriminate between \ttt and \ttbar events. The MVA inputs are chosen from a set of 76 variables using a variable importance framework based on the average gain in the area under the receiver operating characteristic curve when including the variable. The DNN architecture is determined using a Bayesian hyperparameter optimization~\cite{skopt}. The DNN has four hidden layers with 100, 50, 25, and 13 nodes per subsequent layer using the exponential-linear-unit activation function. The top-ranked inputs are primarily related to jet topology, including the $\Delta{R}$ between the resolved top quark candidate with the second-highest tagger score and the \PW dijet, where the latter is defined as the pair of jets within the jet triplet that have the smallest $\Delta{R}$. Further high-ranking input variables are $\Delta{R}$ between the lepton and \PQb-tagged jet with the minimal $\mT(\Pell,\PQb)$, where $\mT$ is the transverse mass~\cite{UA1:1983crd}, and the value of \HT computed from \PQb-tagged jets. Important variables further include kinematic properties of the resolved top quark jet triplet with the second highest tagger score and of \PQb-tagged jets, as well as topological variables, such as the centrality, planarity, sphericity, and Fox--Wolfram moments~\cite{prl.41.1581}. During the training, signal and background samples are split into training, validation, and application sets. In the training, signal and background events are split evenly, but signal events from different production modes are scaled by their respective cross sections relative to other signal events, and similarly for the background events. The network is then optimized on the standard loss function of binary crossentropy with the validation set used to monitor the loss and apply early-stopping regularization. Only the application samples are used for the SR to prevent training bias.

A DNN-based background estimation method called ABCDnn~\cite{arxiv.2008.03636} is used to model the shape of the DNN score distribution of the \ttbar, single top quark, QCD, and EW background using data in five dedicated CRs. These are defined as events with exactly four, five, or at least six jets and either exactly one or at least two \PQb jets, excluding the SR with $\nj\geq{6}$ and $\nb\geq{2}$.
Two ABCDnn models are trained, separately for events with $N_{\text{HOT}}=0$ and $N_{\text{HOT}}\geq1$, using data and simulation from all four eras combined to maximize the training statistics. The CRs are included during the network training, where the model learns how to reshape the DNN score distribution of the simulated \ttbar events to match the one observed in data; $\nj$ and $\nb$ enter the network as control variables that identify the CR of each event.

\begin{figure}[!htp]
  \centering
  \includegraphics[width=1.0\textwidth,trim={1cm 1cm 1cm 1cm},clip]{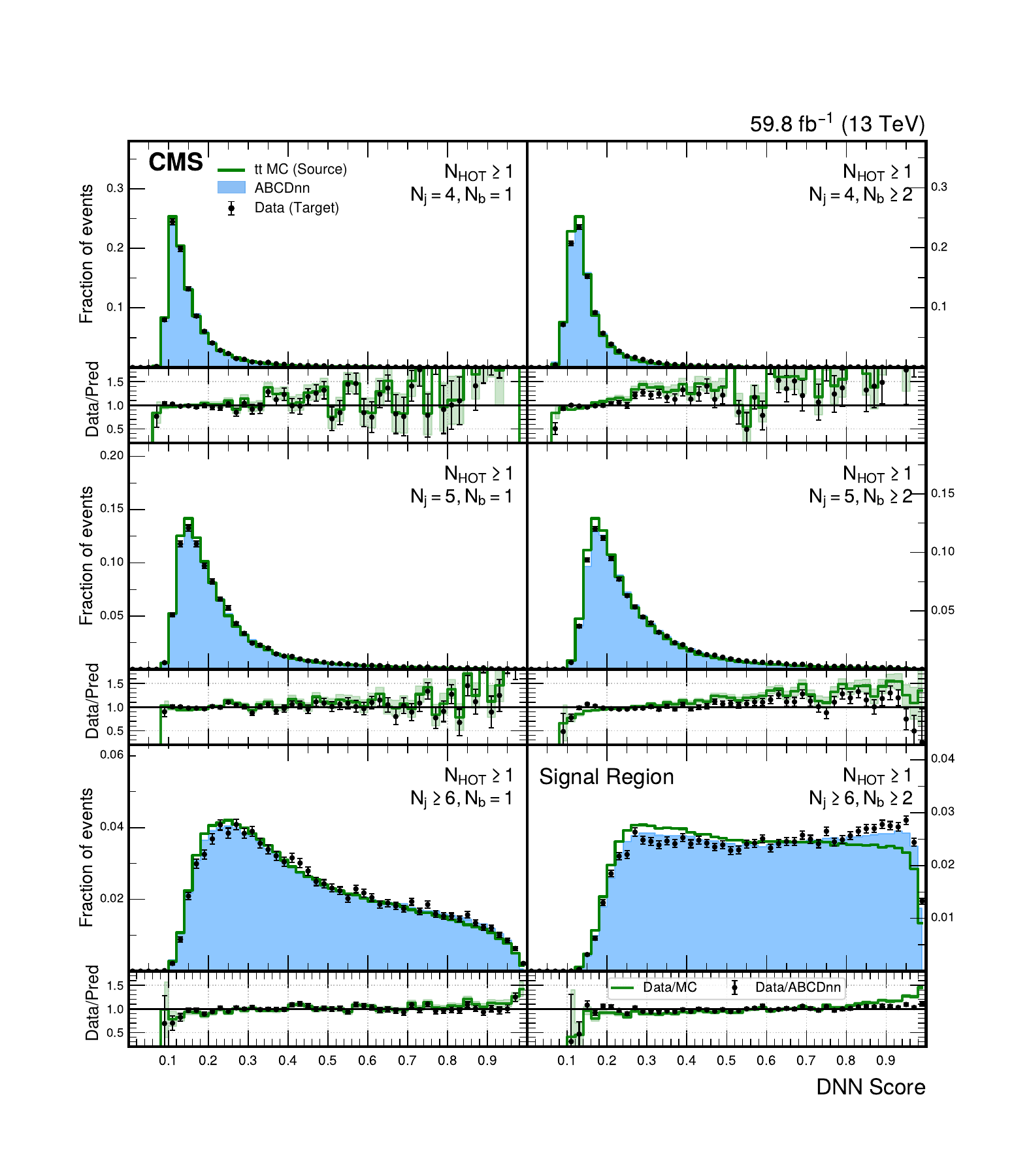} 
  \caption{Distributions of the DNN score for uncorrected simulated \ttbar events (green), the observed data (black markers), and the ABCDnn-corrected prediction (blue) for events with $N_{\text{HOT}}\geq1$ from the 2018 data set. Distributions in the upper, middle, and lower rows are shown for events with four, five, and at least six jets, respectively, whereas the left and right columns differ in the number of \PQb-tagged jets (one and at least two, respectively). The lower panels show the ratio and statistical uncertainty of data to \ttbar simulation before (green histogram) and after (black points with bars) the ABCDnn model is applied.}
  \label{fig:SL ABCDnn}
\end{figure}

The obtained ABCDnn correction is used in place of the nominal prediction for these simulated background processes. This correction differs from event weights because it transforms the DNN score distribution rather than rescaling event yields.
The network is optimized in one CR at a time per epoch comparing the maximum mean discrepancy between the simulation and data DNN score shapes, parameterized using a radial basis function kernel. The CRs are used in the training in order to reduce the signal contamination and prevent overestimating the background contribution in the SRs of the DNN distribution. Because the ABCDnn method can use any distribution as its source, only the \ttbar simulation is used to reduce the transformation complexity while also providing a larger statistical power. Furthermore, processes with more than two top quarks are excluded, because they are not expected to be present in the regions with small $\nj$ and $\nb$, and could be underestimated in the SR prediction. For application, the network extrapolates its prediction for simulated events in the SR. 
An example of the DNN score distributions in the different training CRs and extrapolated SR for the data set recorded in 2018 with $N_{\text{HOT}}\geq1$ is shown in Fig.~\ref{fig:SL ABCDnn}. Similar distributions are observed when the trained models are applied to the 2016 and 2017 data sets with $N_{\text{HOT}}=0$ and ${\geq}1$.

Complementing the ABCDnn shape estimation, the background yield in the SR is estimated using the same regions. An extension of the ABCD method~\cite{arxiv.1906.10831} (extended ABCD method) including two additional CRs is used to obtain an inclusive event weight for the ABCDnn-estimated background. The two additional CRs allow the method to account for correlations between \nj and \nb, improving the prediction accuracy with respect to the traditional ABCD method. The MC-modeled minor backgrounds (four top quark, ttH, and other rare top-associated processes) are subtracted from the CR data yields before the method is applied, as the extended ABCD prediction depends non-linearly on the CR yield ratios and is therefore sensitive to their $\mathcal{O}(1)\%$ contributions. Events with a DNN score less than 0.5 are used to validate the ABCDnn model accuracy, while the remaining events are used for signal extraction.

\graphicspath{{strategy SSDL ML}}

\subsection{Same-sign dilepton and multilepton final states}
\label{section: strategy SSDL ML}
In the SSDL and ML channels, most of the \ttbar and \PZ boson background is reduced after the preselection, mainly because of the same-sign dilepton or multilepton requirements. However, a nonnegligible number of background events containing nonprompt or misidentified leptons still pass the SR selection. To overcome the limited statistical precision with which these processes are simulated, they are estimated from data in background-enriched CRs. 

\begin{figure}[!htp]
    \centering
    \includegraphics[width=0.47\textwidth]{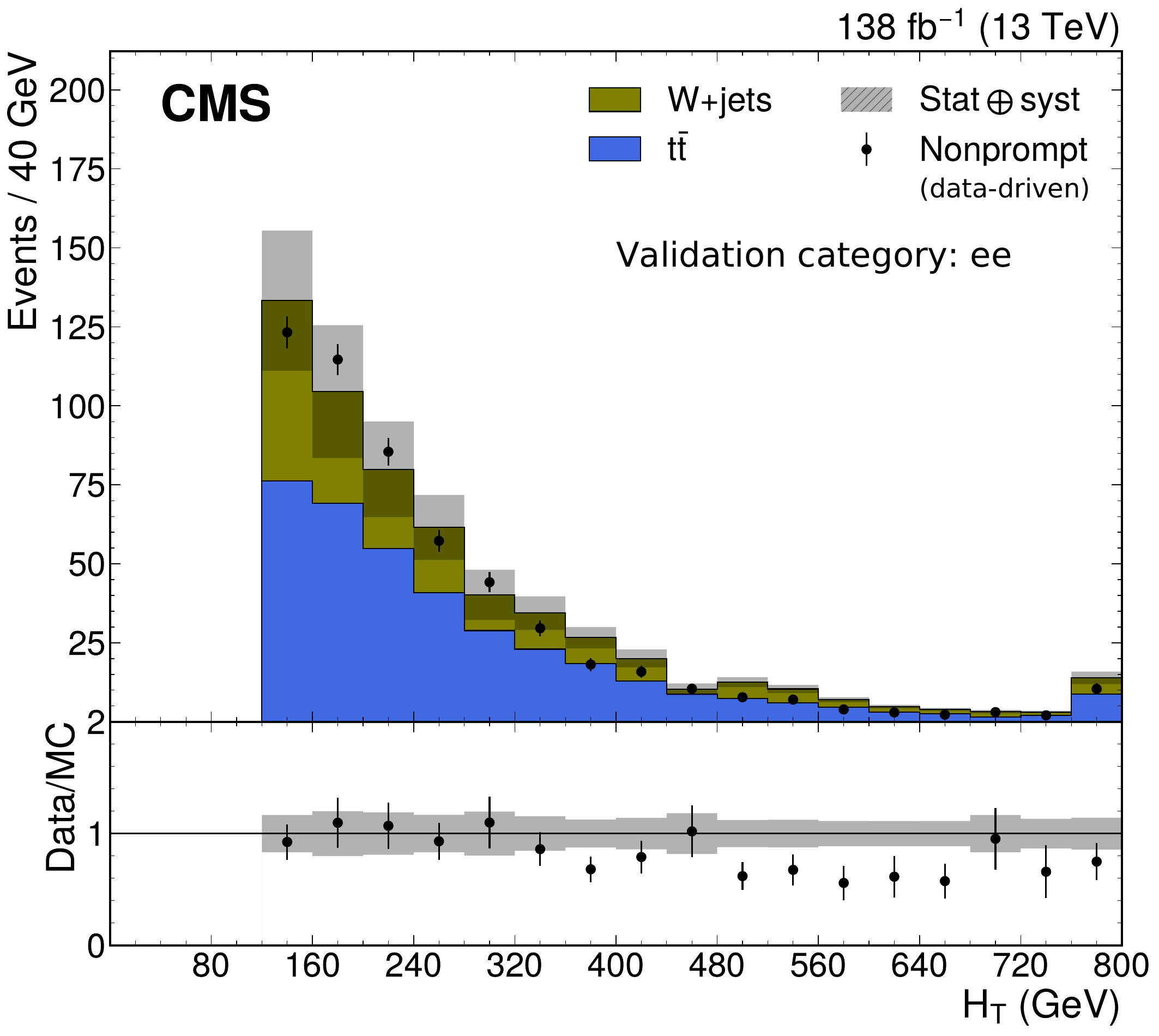}
    \includegraphics[width=0.47\textwidth]{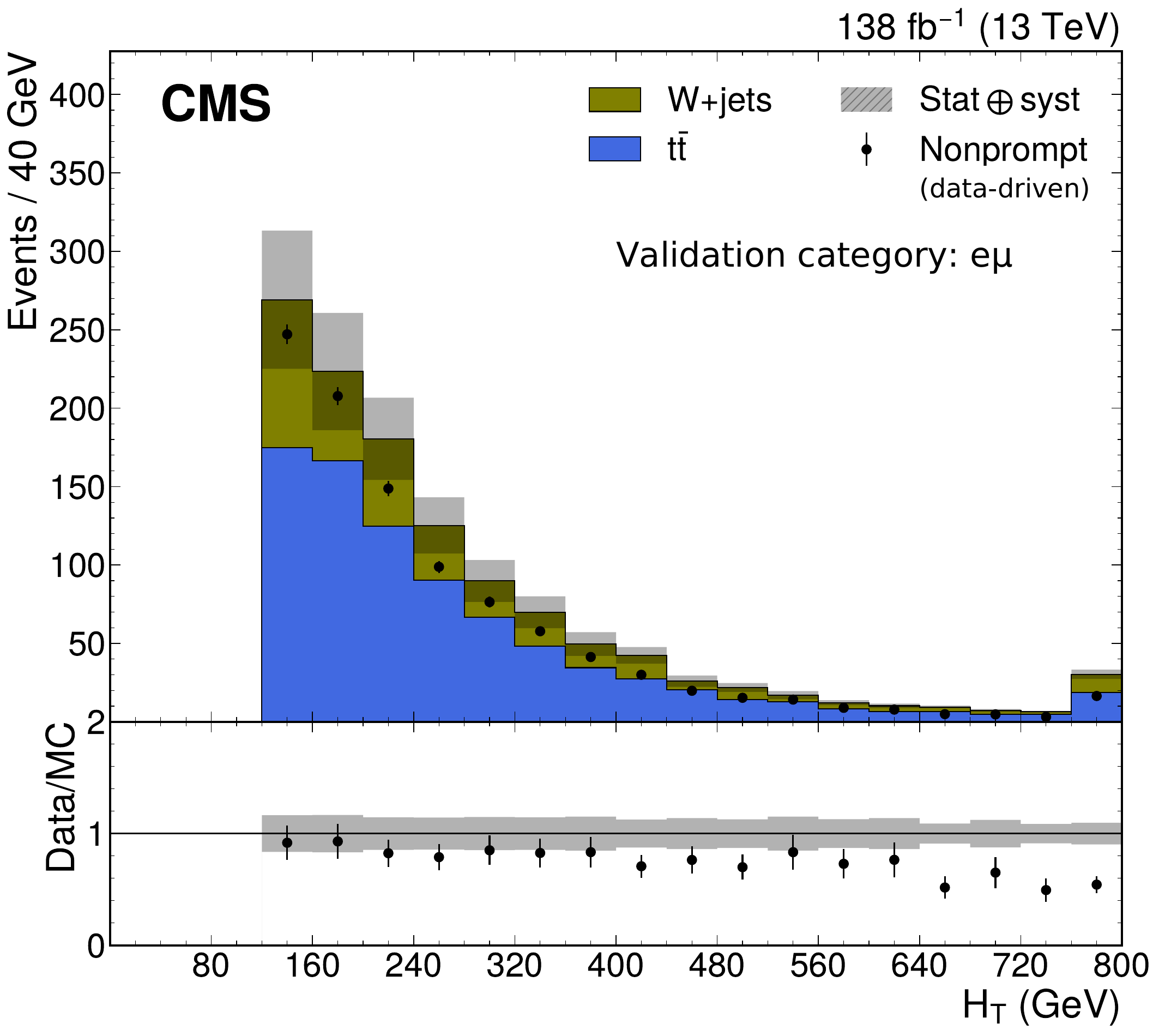}
    \includegraphics[width=0.47\textwidth]{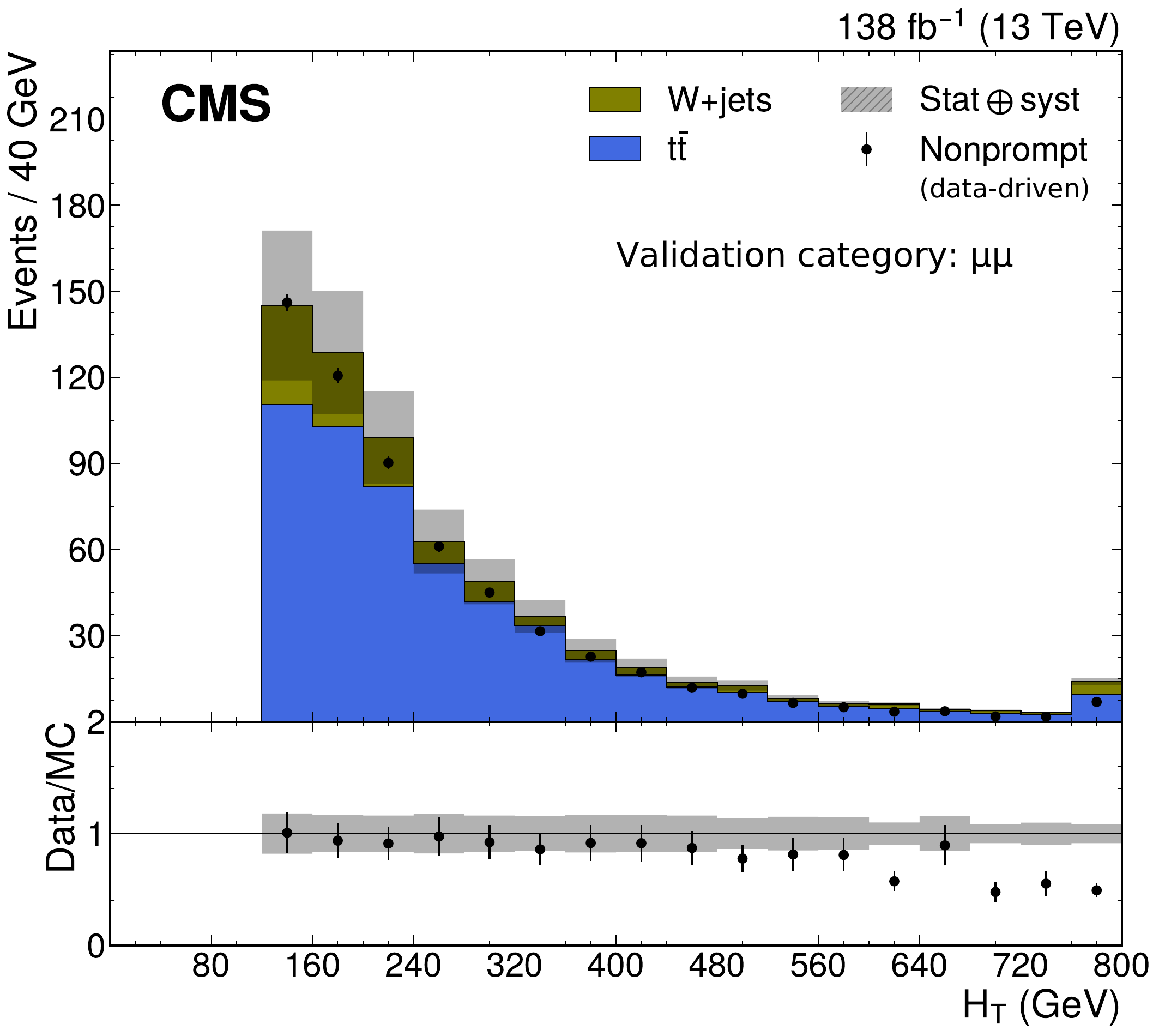}
    \caption{Distributions of \HT validating the estimation of the nonprompt-lepton background. The distributions are separated by lepton flavor: $\Pe\Pe$ (upper left), $\Pe\PGm$ (upper right), and $\PGm\PGm$ (lower). The stacked histograms show the SM background predictions in the validation region. These are compared to the distributions obtained from the data-driven background estimation (black markers). The hatched band represents the total uncertainty in the sum of the SM backgrounds, including the statistical uncertainty of the simulated samples and the applied systematic uncertainties.}
    \label{fig:nonprompt_closure_datadriven}
\end{figure}

The misidentification rate is derived by subtracting the predicted contribution of EW events with prompt leptons from the observed data count in a CR enriched in nonprompt leptons.
The CR in which the nonprompt-lepton misidentification rate is measured contains events with one lepton, one jet with $\Delta{R}(\mathrm{j},\Pell)>1$, and $\ptmiss<30\GeV$. The dominant process with nonprompt leptons in this CR is QCD multijet production.
This differs from the SR, in which the dominant source of nonprompt leptons is \ttbar production with nonprompt leptons originating from \PQb hadron decays. The \PW and \PZ boson processes also contribute to a lesser extent. To emulate the nonprompt leptons coming from \ttbar events in the SR, the jet in the CR is required to satisfy a \textsc{DeepJet} \PQb tagging requirement, tuned separately for each data-taking year, to more closely resemble the nonprompt-lepton production coming from \PQb hadron decays. In addition, the \pt of fake leptons is rescaled using the ratio of the lepton \pt to the \pt of the closest jet, so that the fake-lepton \pt distribution matches the tight-lepton one and the dependence of the misidentification rate on the lepton origin is reduced. A fit to the \HT distribution in bins of lepton \pt and $\eta$ is performed to extract separate scale factors for the EW contributions (\ttbar, \PZ, and \PW production) and multijet samples in a region with a $\ptmiss<30\GeV$ selection. With these scale factors applied, the rescaled prompt-lepton EW prediction is subtracted from the observed data in the CR to extract the misidentification rate. This measured misidentification rate is validated against data in the preselection region.
The closure is evaluated in different combinations of leptons: $\Pe\Pe$, $\Pe\PGm$, and $\PGm\PGm$, as shown in Fig.~\ref{fig:nonprompt_closure_datadriven}.
Good agreement between the data and the prediction is observed across all three lepton-flavor combinations within the quoted uncertainties.
The residual differences, including those in the high-\HT tail, are covered by the 30\% log-normal normalization uncertainty assigned to the nonprompt-lepton background in the final fit, which is derived from this closure test.

\begin{figure}[!htp]
    \centering
    \includegraphics[width=0.47\textwidth]{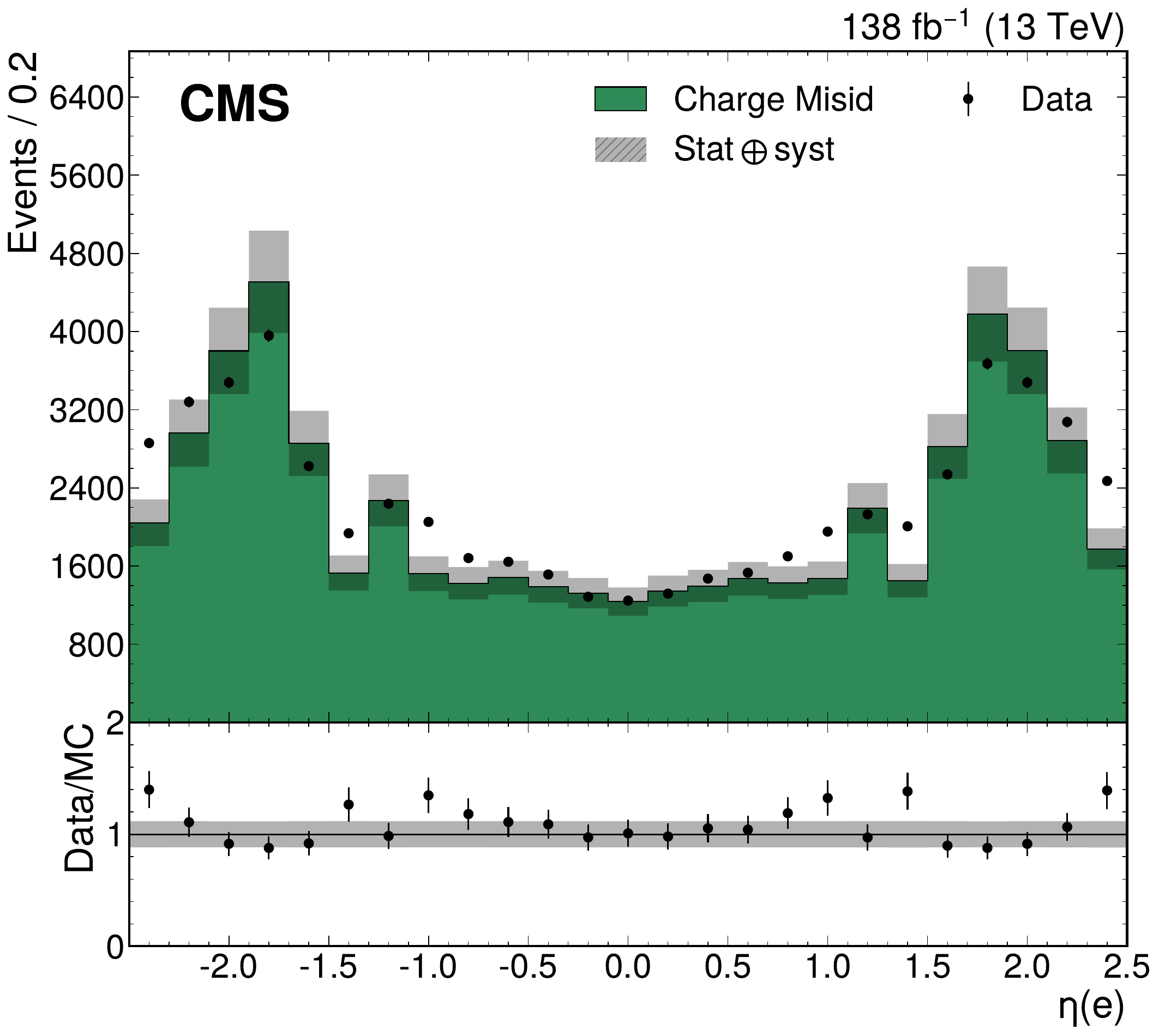}
    \includegraphics[width=0.47\textwidth]{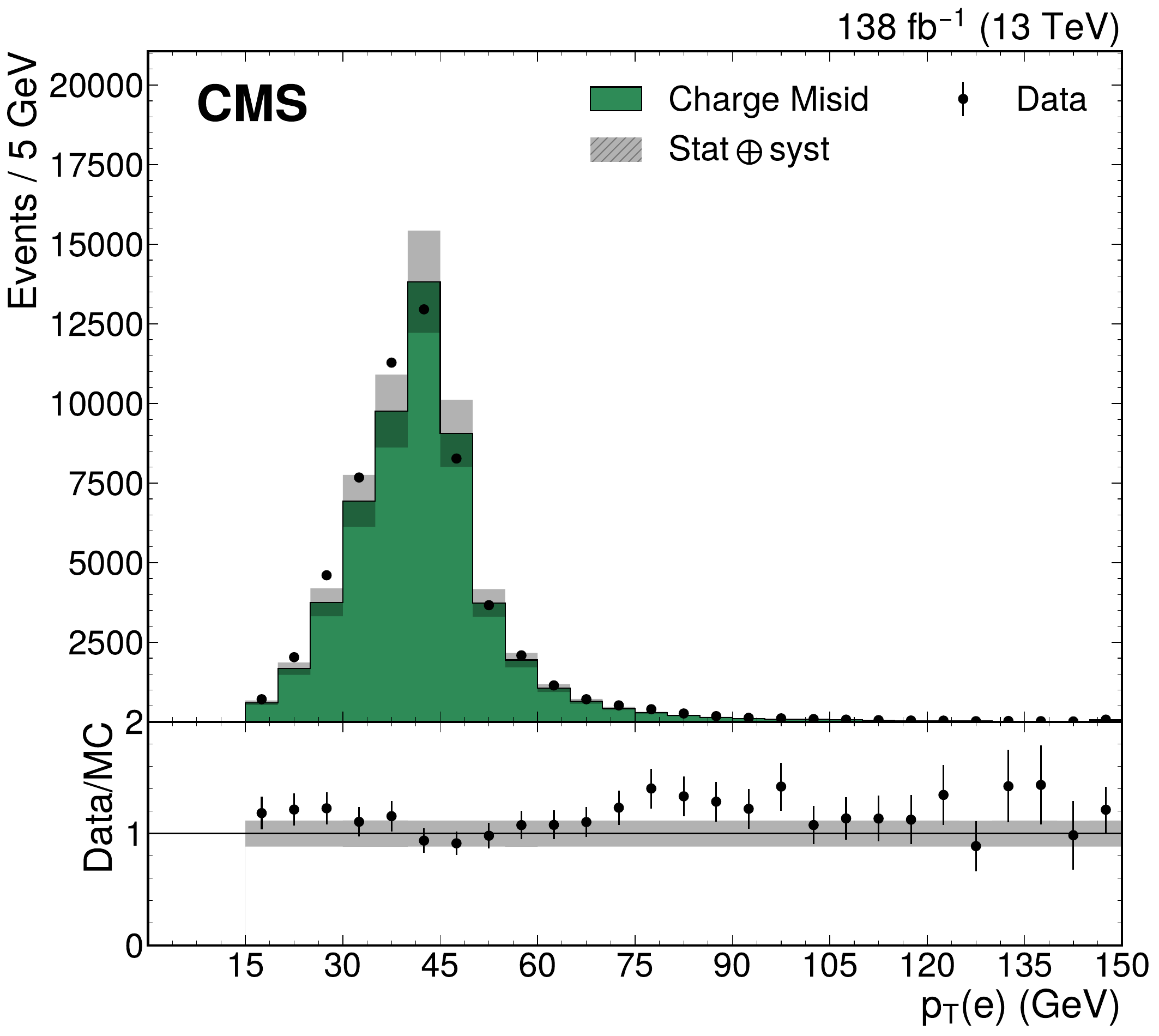}
    \caption{Distributions of the lepton $\eta$ (left) and \pt (right) showing the closure of the electron charge misidentification rate.}
    \label{fig:charge_misID_closure}
\end{figure}

Charge misidentification is negligible for muons since their momentum is measured more precisely and they do not suffer from bremsstrahlung, unlike electrons. Additionally, charge misidentification is negligible in the ML final state because it would require a much rarer topology with three same-sign leptons. The charge misidentification rate for electrons is measured in a CR with the same selections as the preselection region, except with a lowered \HT requirement ($\HT>100\GeV$) to increase the overall event yield given that the charge misidentification rate is very small. The rate is determined from the reconstructed and generator-level charge in \ttbar simulated events. The measured charge misidentification rate is validated in a region enriched in events with lepton pairs originating from \PZ boson decays and erroneously reconstructed with the same charge sign, and compared to data, as shown in Fig.~\ref{fig:charge_misID_closure}.

The SSDL and ML signal regions share two BDT discriminants. Both are trained using the same background samples, primarily made up of \ttbar production in association with additional particles and processes producing nonprompt leptons, but treat either the \tttt or \ttt samples as signal with the respective other sample included in the background set. The shared background samples include the prompt dilepton and multilepton processes expected in the SSDL and ML final states and exclude samples used for the background estimation methods. The background processes are weighted according to their cross sections and the events are split into training, validation, and application sets.

\begin{figure}[!htp]
    \centering
    \includegraphics[width=0.55\textwidth]{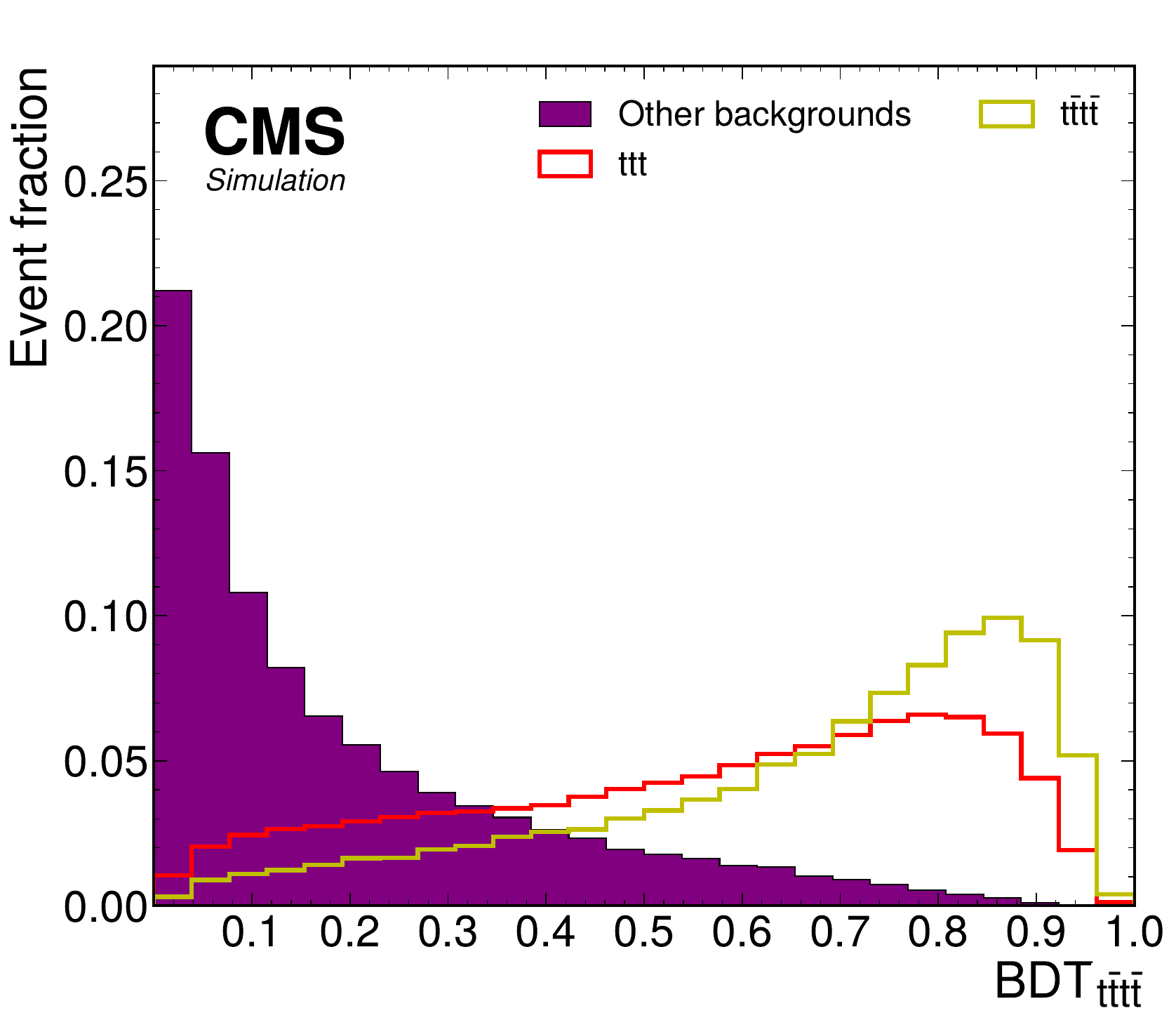}
    \caption{Distributions of the four top quark BDT score after training with normalized distributions for \tttt, and \ttt plus other SM backgrounds.}
    \label{fig:4top_BDT}
\end{figure}

For the \tttt BDT, four top quark processes are considered as signal with the three top quark contribution weighted to be equally important as other background processes. The corresponding distribution after training is presented in Fig.~\ref{fig:4top_BDT}. As can be seen, the \ttt and \tttt distributions have distinct shapes, with the \tttt distribution concentrated at higher values of the \tttt BDT. The three top quark BDT is trained analogously, with the \ttt processes as signal and the \tttt sample included among the backgrounds, and it is used as the signal discriminant in the SSDL and ML signal regions. The BDT hyperparameters are optimized similarly to the Bayesian method used in the SL category.

Two additional control regions are included in the likelihood fit. 
The four top quark CR is defined by requiring the \tttt BDT discriminant to be greater than 0.85. The value is chosen as a compromise between retaining sensitivity to the \ttt signal and reducing the \tttt contamination in the most signal-sensitive region.
The $\ttbar\PZ$ CR is defined by inverting the $\abs{m^{\text{reco}}_{\Pell\Pell}-m_{\PZ}}$ requirement of the SR definition. This region is used to validate the agreement between data and simulation for the \tttt and \ttt BDTs, as well as to constrain the $\ttbar\mathrm{\PZ}$ yield during the likelihood fit.

The SSDL/ML contribution to the simultaneous likelihood fit uses four regions: the \tttt CR considering only the overall event yield, the $\ttbar\PZ$ CR of which the \HT distribution is fitted, and the two SSDL and ML SRs, where the same \ttt BDT discriminant is used in both. The SL contribution to the same fit uses the DNN score distribution in the signal region of $\nj \geq 6$ and $\nb \geq 2$, split by lepton flavor and $N_{\text{HOT}}$, as described in Section~\ref{section: strategy SL}. The background estimates from control samples in data for events with nonprompt or charge-misidentified leptons are used, while the signal and remaining backgrounds are modeled using MC simulation. 

\section{Systematic uncertainties}
\label{section:uncertainties}
Different sources of systematic uncertainties are considered, in most cases affecting both the signal and the background. These uncertainties are incorporated as nuisance parameters in the simultaneous likelihood fit used to extract the signal, described in more detail below.

Uncertainty sources are shared between the SL, SSDL, and ML channels except for a few exceptions because of different strategies employed, \eg, the uncertainties associated with the ABCDnn and the extended ABCD methods, which are considered only for the SL channel.

If an uncertainty source has an effect on the shape of the fitted distribution, alternative templates corresponding to a ${\pm}1$
standard deviation shift are provided and the corresponding nuisance parameter is assigned a Gaussian probability distribution in the fit. If the uncertainty only affects the normalization of a process, a nuisance parameter with a log-normal distribution is used in the fit. The systematic uncertainties can be broadly categorized as event-level, object-level, theoretical, and analysis method uncertainties.

The event-level uncertainties include uncertainties such as that in the integrated luminosity. The integrated luminosities for the 2016, 2017, and 2018 data-taking years have 1.2--2.5\% individual uncertainties~\cite{CMS:2021xjt,CMS:2026mqq}, while the overall uncertainty for the 2016--2018 period is 0.73\%.
The pileup modeling also contributes as a source of uncertainty and it is estimated by varying the total pp inelastic cross section by ${\pm}4.6\%$~\cite{CMS:2018mlc}.
During the 2016 and 2017 data-taking periods, a gradual shift in the timing of the inputs of the ECAL level-1 trigger in the $\abs{\eta} > 2.0$ region caused a trigger inefficiency, denoted as ``prefiring''~\cite{CMS:2021yvr,CMS:2020cmk}. The trigger missed between 10\% and 20\% of the events containing an electron (of $\pt \gtrsim 50$\GeV) or a jet (of $\pt \gtrsim 100$\GeV) in the $2.5 < \abs{\eta} < 3.0$ range, the exact loss depending on the \pt and $\eta$ of the trigger object. Correction factors were computed from data and applied to the acceptance evaluated by simulation.

The object-level uncertainty sources include effects due to triggers, reconstruction, identification, and isolation.
Uncertainties related to the choice of triggers are considered in each channel. Lepton reconstruction and selection also affect the result, and scale factors are applied to the simulated processes to mimic the measured reconstruction and selection efficiencies of leptons in data. The uncertainties associated with these scale factors are binned in \pt and $\eta$, and are of the order of 2\% per lepton for both electrons and muons, measured using a data sample enriched in $\PZ \to \Pell\Pell$ events. To take into account the jet energy scale and resolution uncertainties, the reconstructed jet four-momenta in simulation are varied according to the uncertainties in the jet energy scale, which are split into different uncorrelated sources. Additionally, the \pt of the jets is stochastically varied within the resolution of the detector. These uncertainties are coherently propagated to all variables, including the $\ptmiss$~\cite{CMS:2016lmd}.
The various jet-tagging algorithms also have corresponding uncertainty sources. The \PQb tagging and light jet mistagging rate scale factors and the respective uncertainties are measured in independent control samples~\cite{CMS:2017wtu} and propagated to the analysis.

Uncertainties associated with the background estimation from data are taken into account for the corresponding processes. 
In the SSDL and ML channels a conservative normalization uncertainty of 30\% (20\%) for the nonprompt lepton (charge misidentification) contributions is considered. These values are obtained in CRs by comparing data to simulation after applying the measured misidentification rates to simulated events.
In the SL channel, the uncertainties from the ABCDnn shape estimation as well as the extended ABCD yield estimation are taken into account. The ABCDnn method introduces three sources of uncertainty varying the transformed DNN score based on variations of the first and second moments of the output distribution, and the first moment of the input distribution, which is then propagated through the network. The maximum amplitude of each variation is 10\% of the ABCDnn prediction.
During the fit, each of the three sources is introduced both as an inclusive variation (over the full fitted DNN score range) and as two partial variations covering the DNN score ranges 0.5-0.75 and 0.75-1.0 separately, with the inclusive and partial variations treated as independent nuisance parameters.
The extended ABCD method has three sources of uncertainty on the overall normalization: the statistical uncertainty on the predicted SR yield, a systematic uncertainty from the propagation of the Poisson errors on the five CR yields through the method, and a closure uncertainty from the comparison of the data-driven and MC-based yield predictions.
The ABCDnn and extended ABCD uncertainties are treated as uncorrelated across the data-taking eras and fit categories.

The theoretical uncertainty sources include uncertainty from both simulation modeling and predicted cross sections. The simulated events include variations of the PDFs, strong coupling constant, initial- and final-state radiation, and the renormalization and factorization scales.
The uncertainties due to the choice of PDF are estimated by reweighting the samples to the NNPDF 3.0~\cite{NNPDF:2014otw} replicas for the 2016 data set and the NNPDF 3.1~\cite{NNPDF:2017mvq} Hessian variations for the 2017 and 2018 data sets, which are then combined as described in Ref.~\cite{Butterworth:2015oua}.
The variations in the parton shower initial- and final-state-radiation scales are calculated by independently varying these up and down by a factor of 2.
For the factorization and renormalization scales, a set of weights that represent a change of these scales by a factor of 2 or 0.5 is applied. 
Uncertainties originating from the limited size of the simulated signal and background samples are included by allowing each kinematic bin used in the signal extractions to fluctuate independently within its statistical uncertainty following Ref.~\cite{BARLOW1993219}.
Uncertainties in the normalization of processes not estimated from data are also taken into account, \eg, the uncertainty due to differences between the predictions of different event generators, which are below 10\% for the most relevant backgrounds.

Among the systematic uncertainties, the largest sources come from jet energy, \textsc{DeepJet} \PQb tagging, and normalization uncertainties of processes not estimated from data. For the SL channel, the uncertainties related to the background estimation, namely the ABCDnn and extended ABCD methods, dominate.

\section{Results}
\label{section:results}

\begin{figure}[!htbp]
    \centering
    \includegraphics[width=0.49\textwidth]{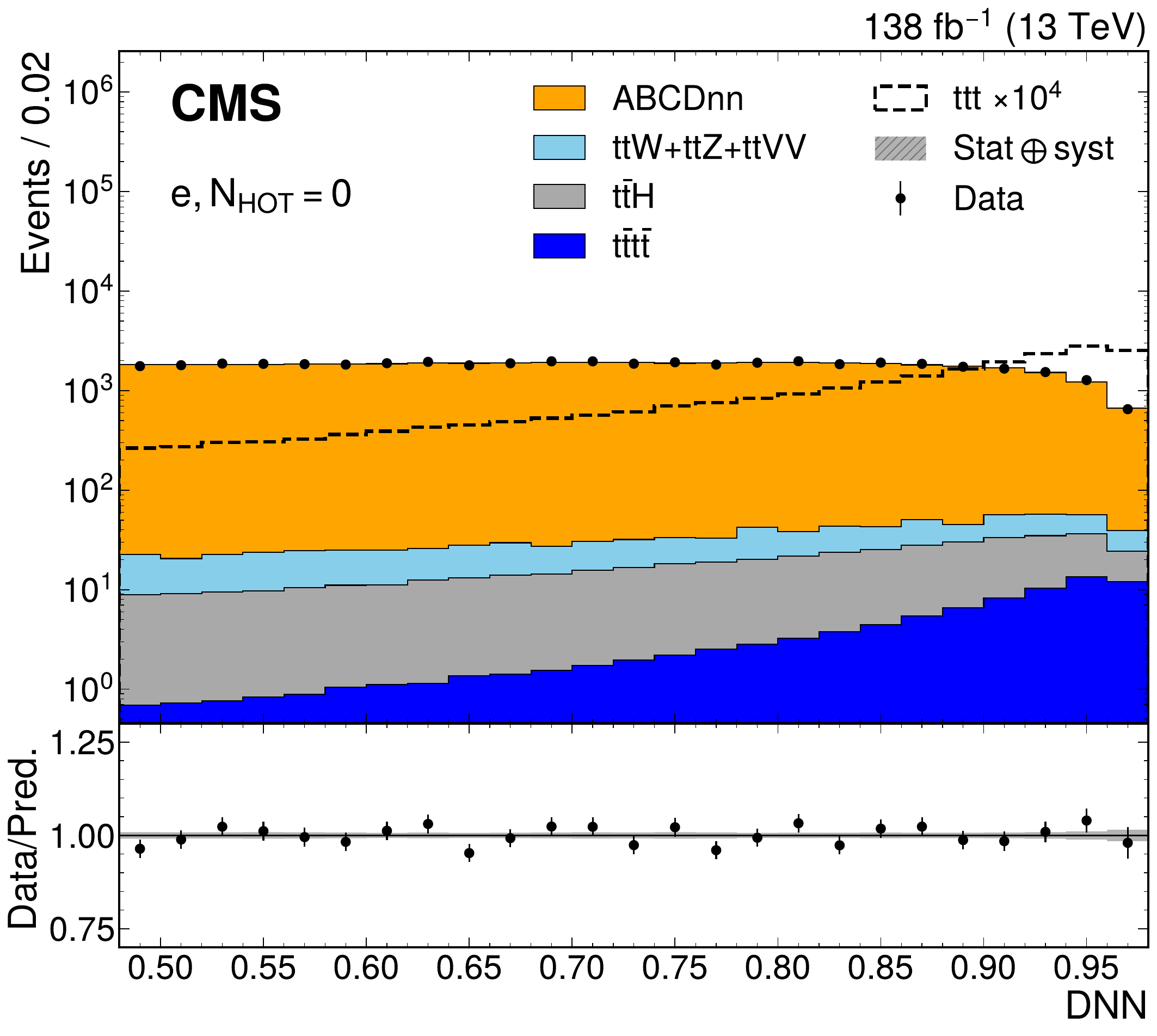} 
    \includegraphics[width=0.49\textwidth]{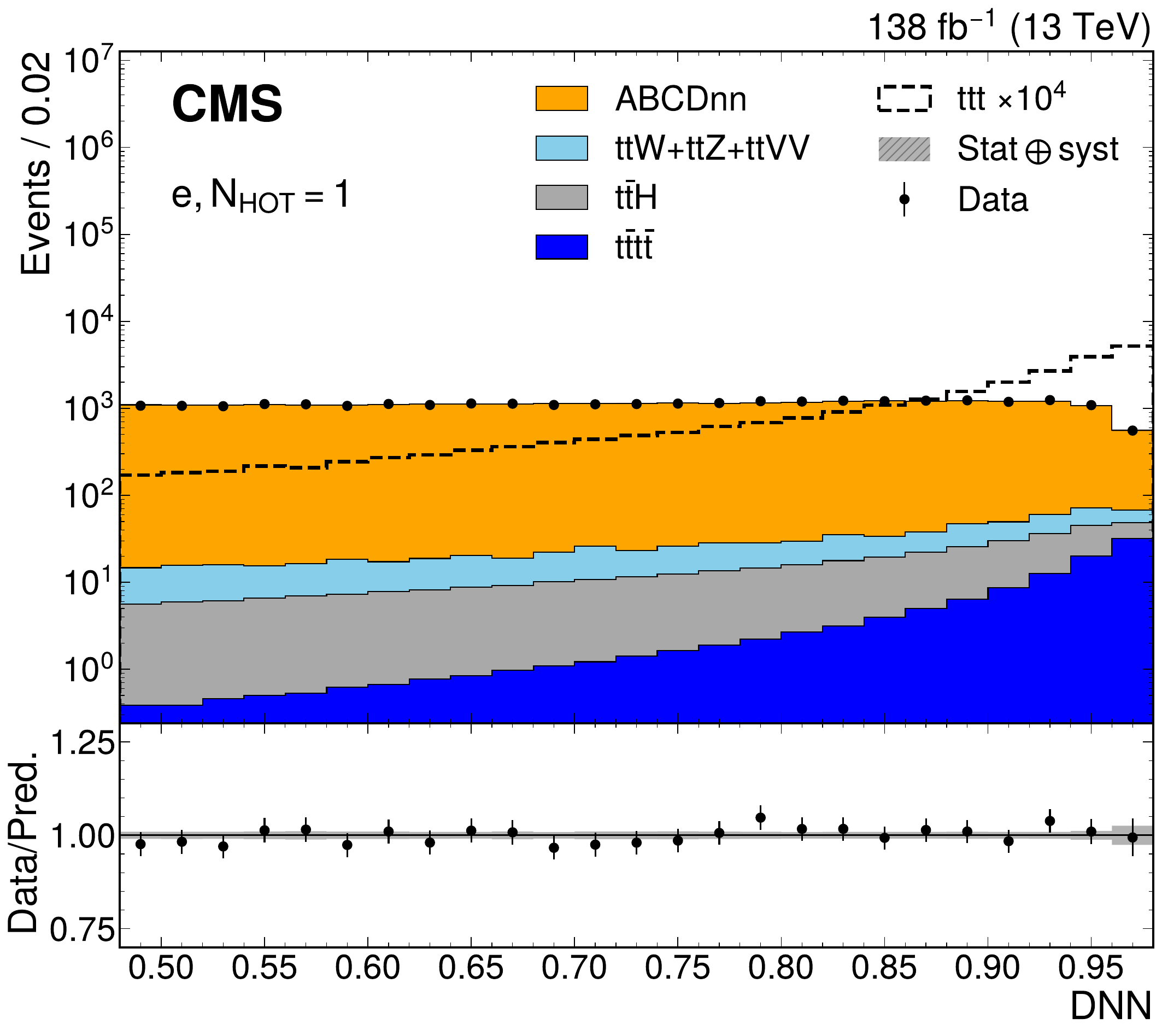}
    \includegraphics[width=0.49\textwidth]{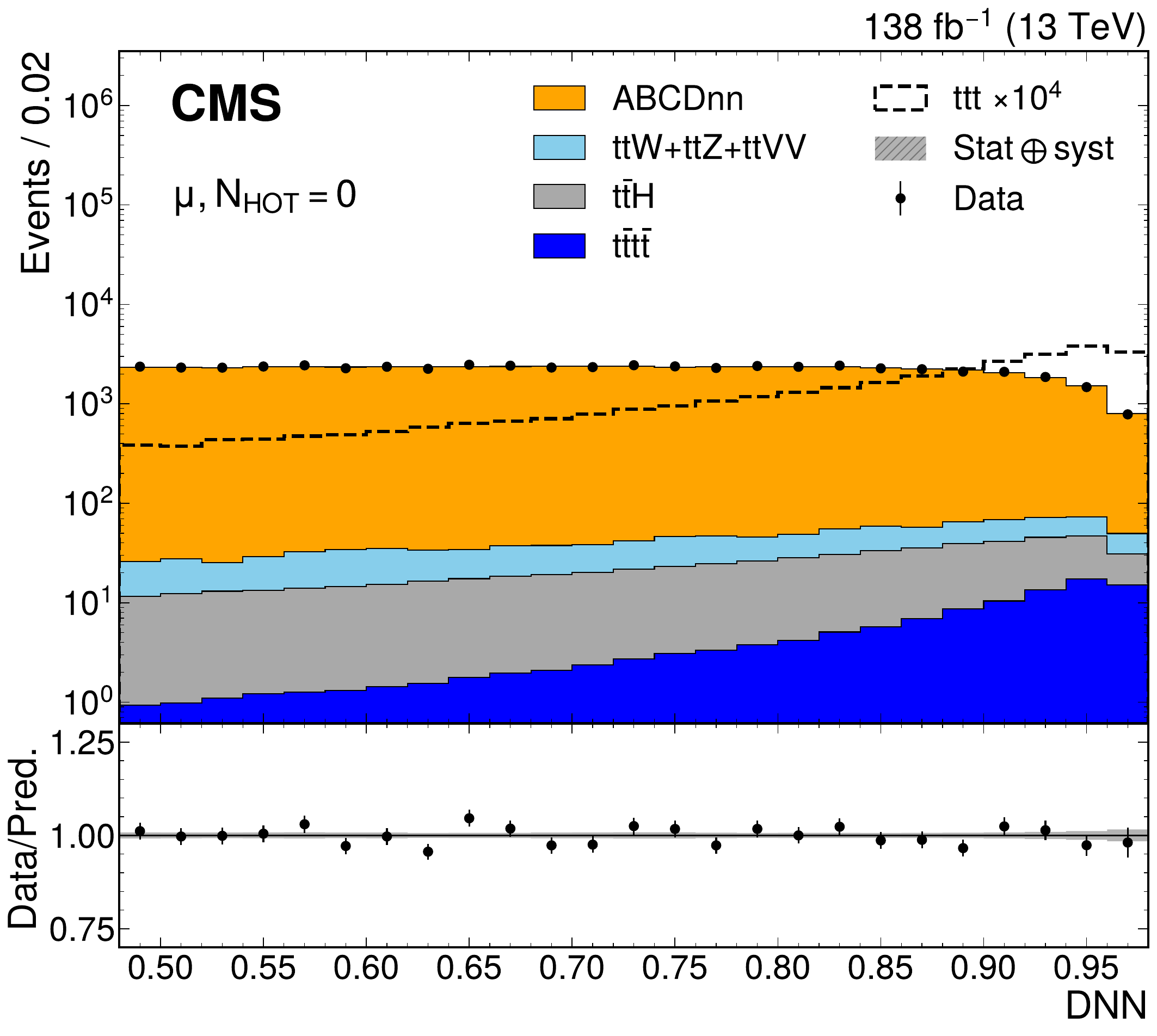} 
    \includegraphics[width=0.49\textwidth]{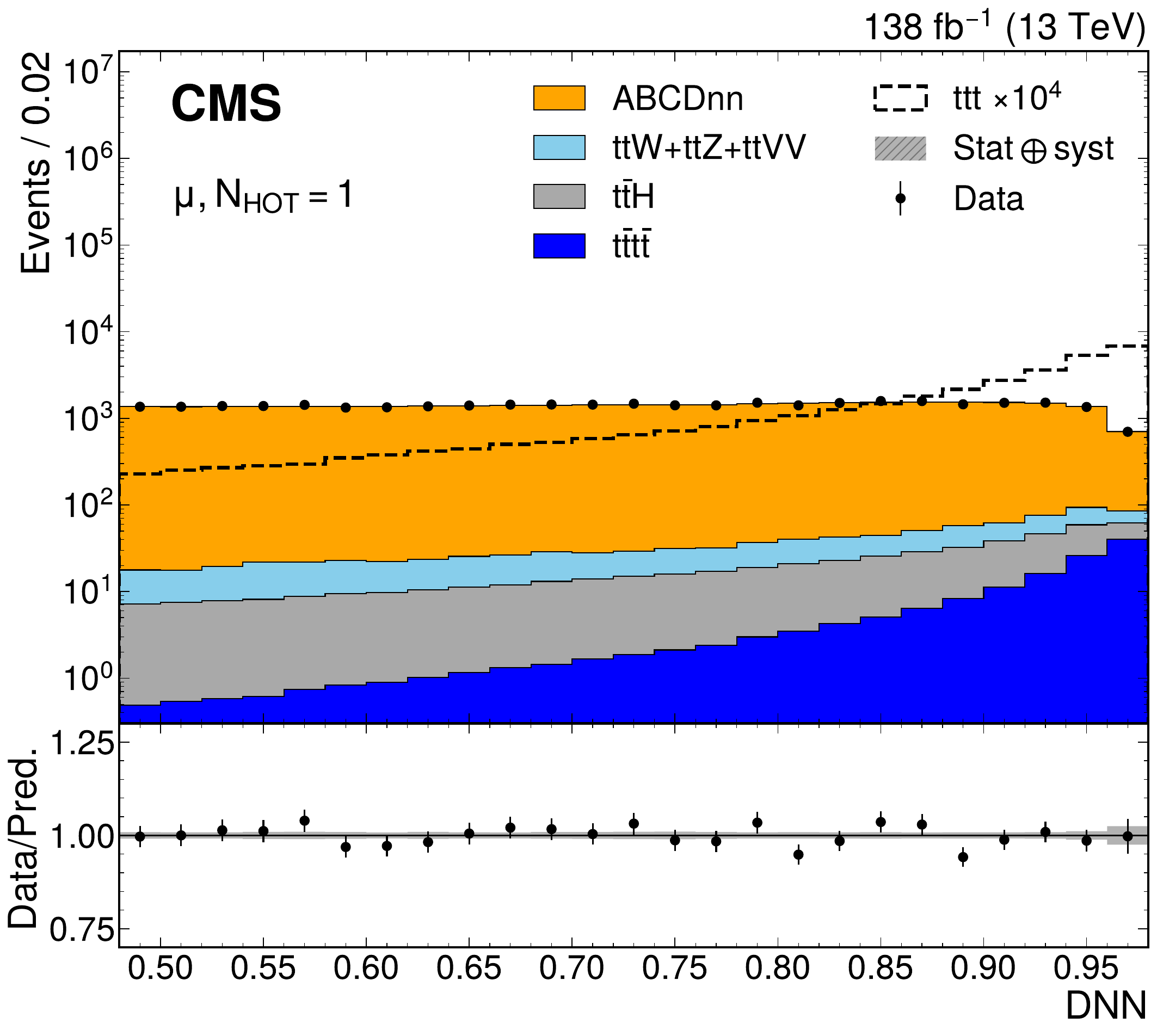} 
    \caption{Distribution of the DNN score in the SL channel in the SRs with $N_{\text{HOT}}=0$ (left column) or $N_{\text{HOT}}\geq1$ (right column) in the electron channel (upper row) and muon channel (lower row) after a signal-plus-background fit across all channels. The solid histograms for the simulated SM backgrounds, including the four top quark process, are stacked, while the three top quark signal distribution is overlaid. The gray shaded area in the upper and lower panels represents the total uncertainty in the sum of the SM backgrounds and signal. The data are represented by black markers with the vertical bar indicating the associated statistical uncertainty. The last bin contains overflow events. The lower panels show the ratio of data to the postfit SM background. The ABCDnn component (orange) represents the data-driven estimate of the \ttbar, single top quark, QCD, and electroweak backgrounds}
    \label{fig: postfit-combined-sl}
\end{figure}

\begin{figure}[!htbp]
 \centering
 \includegraphics[width=0.49\textwidth]{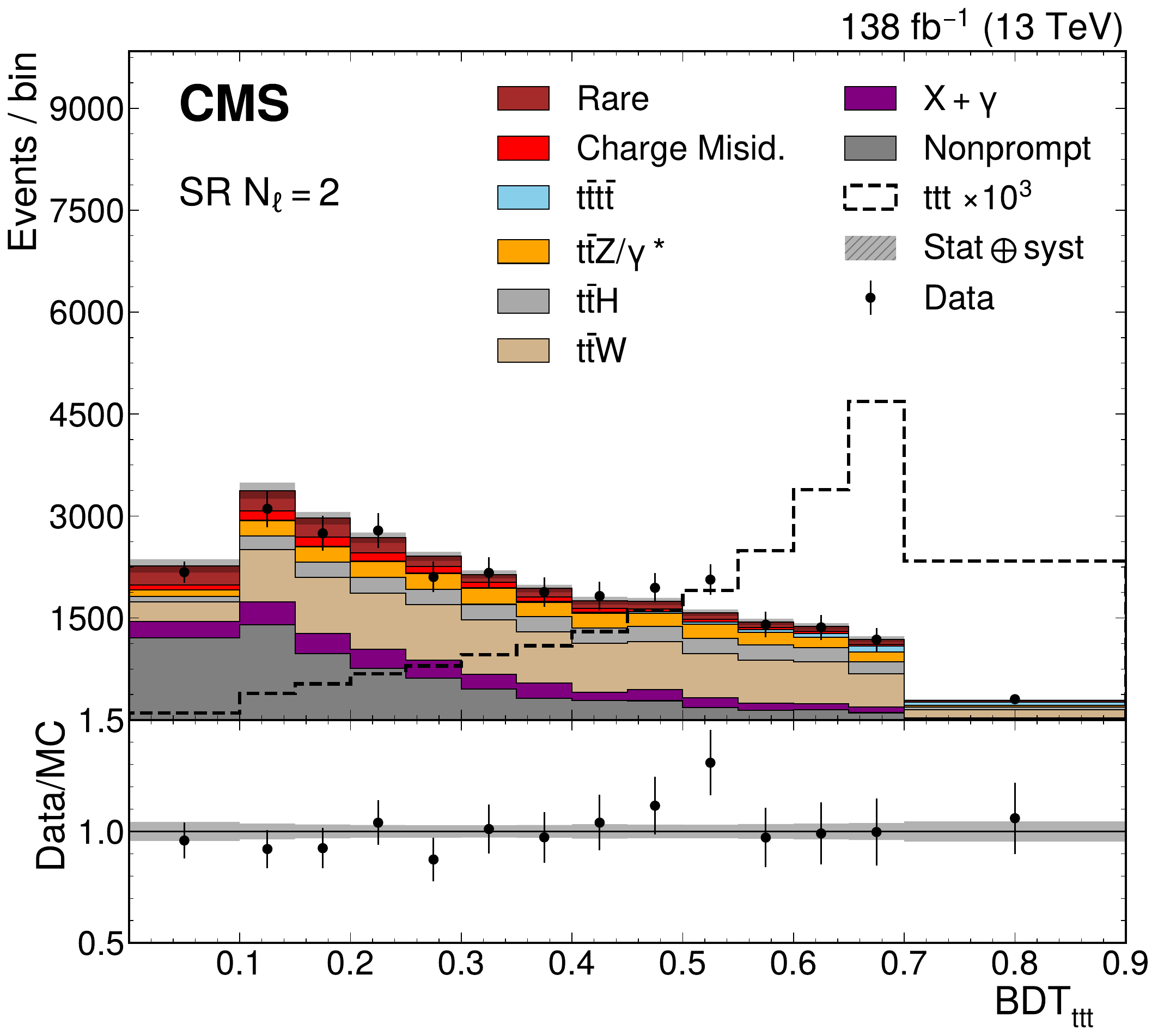}
 \includegraphics[width=0.49\textwidth]{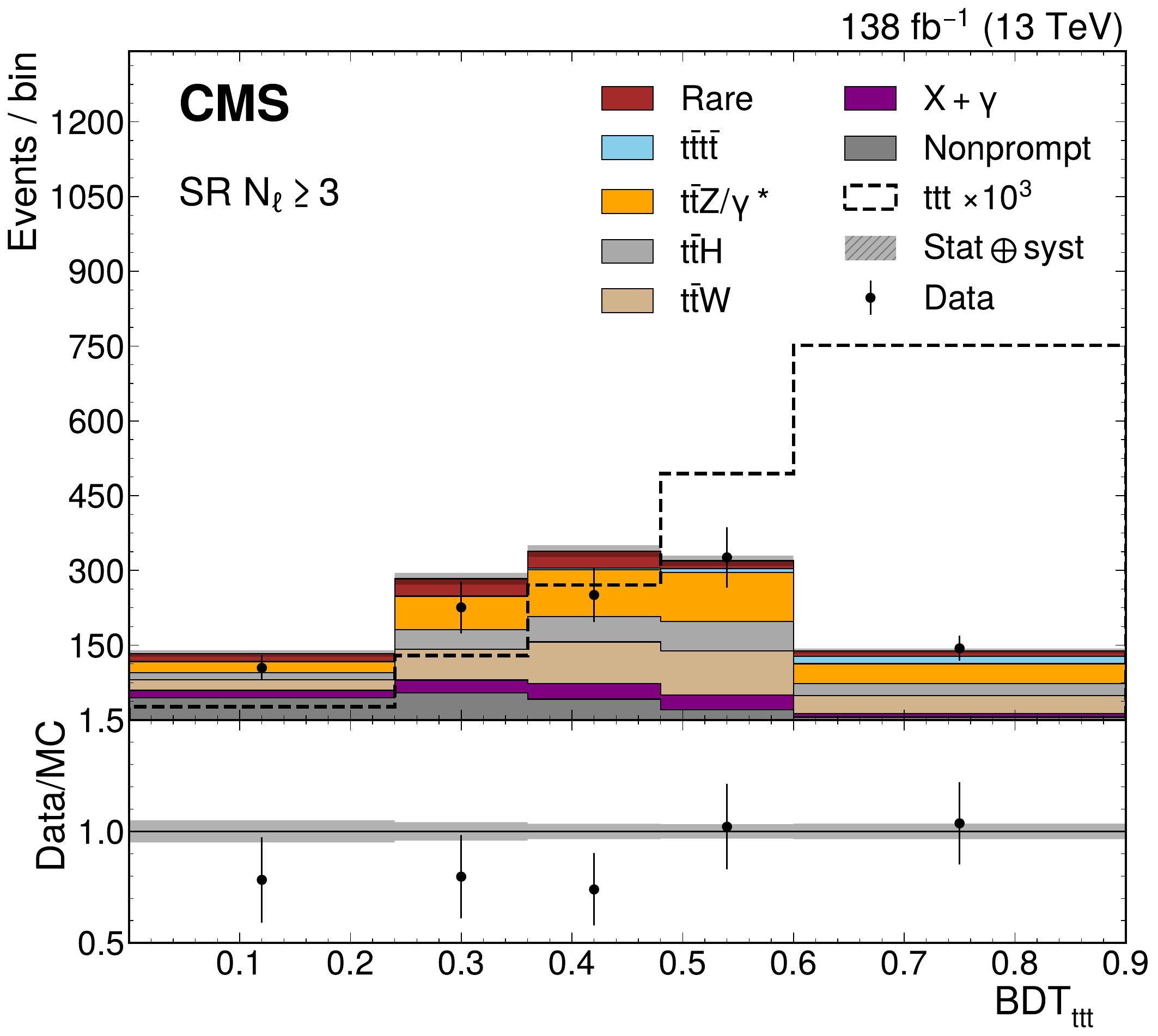}
 \includegraphics[width=0.49\textwidth]{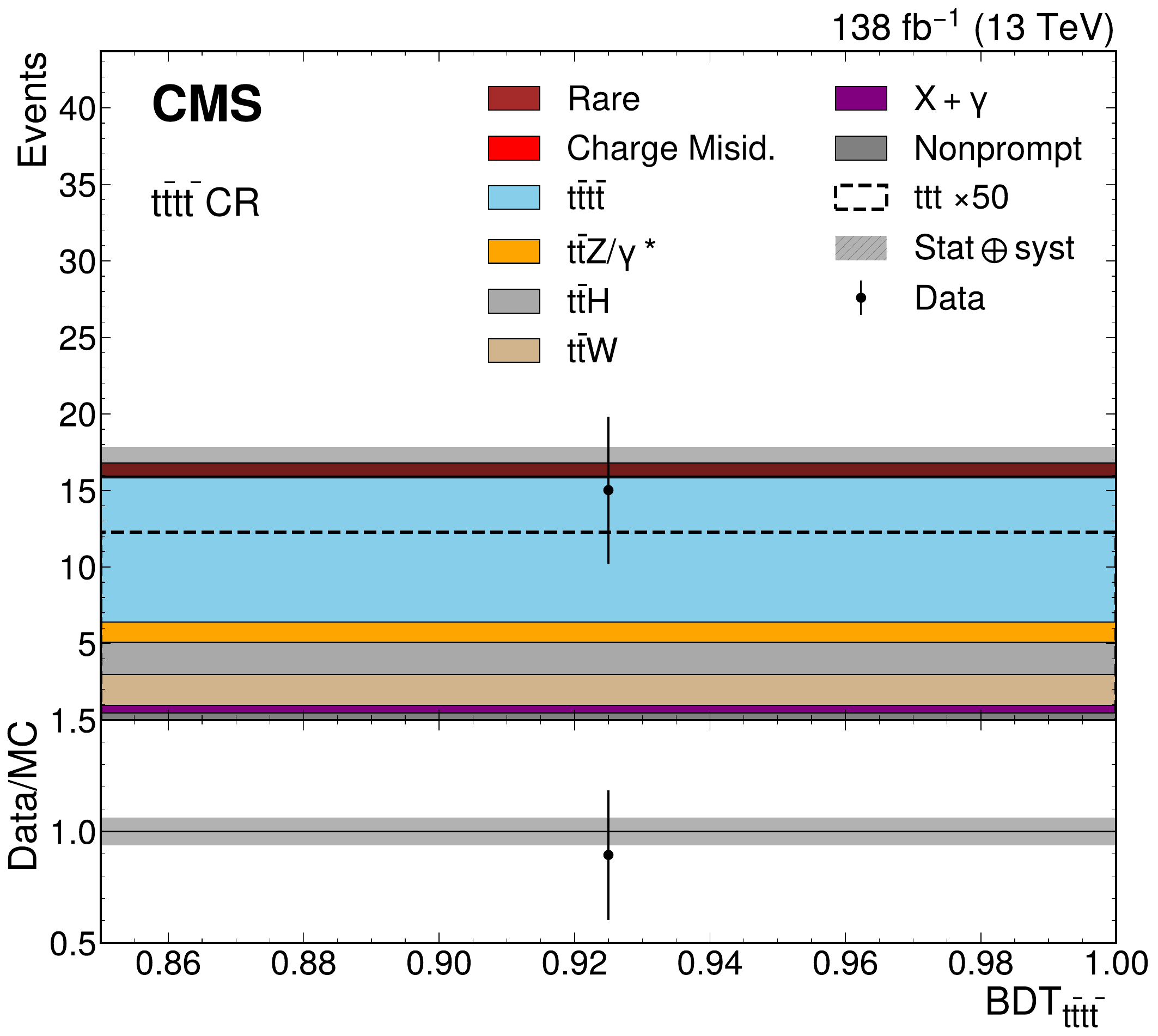}
 \includegraphics[width=0.49\textwidth]{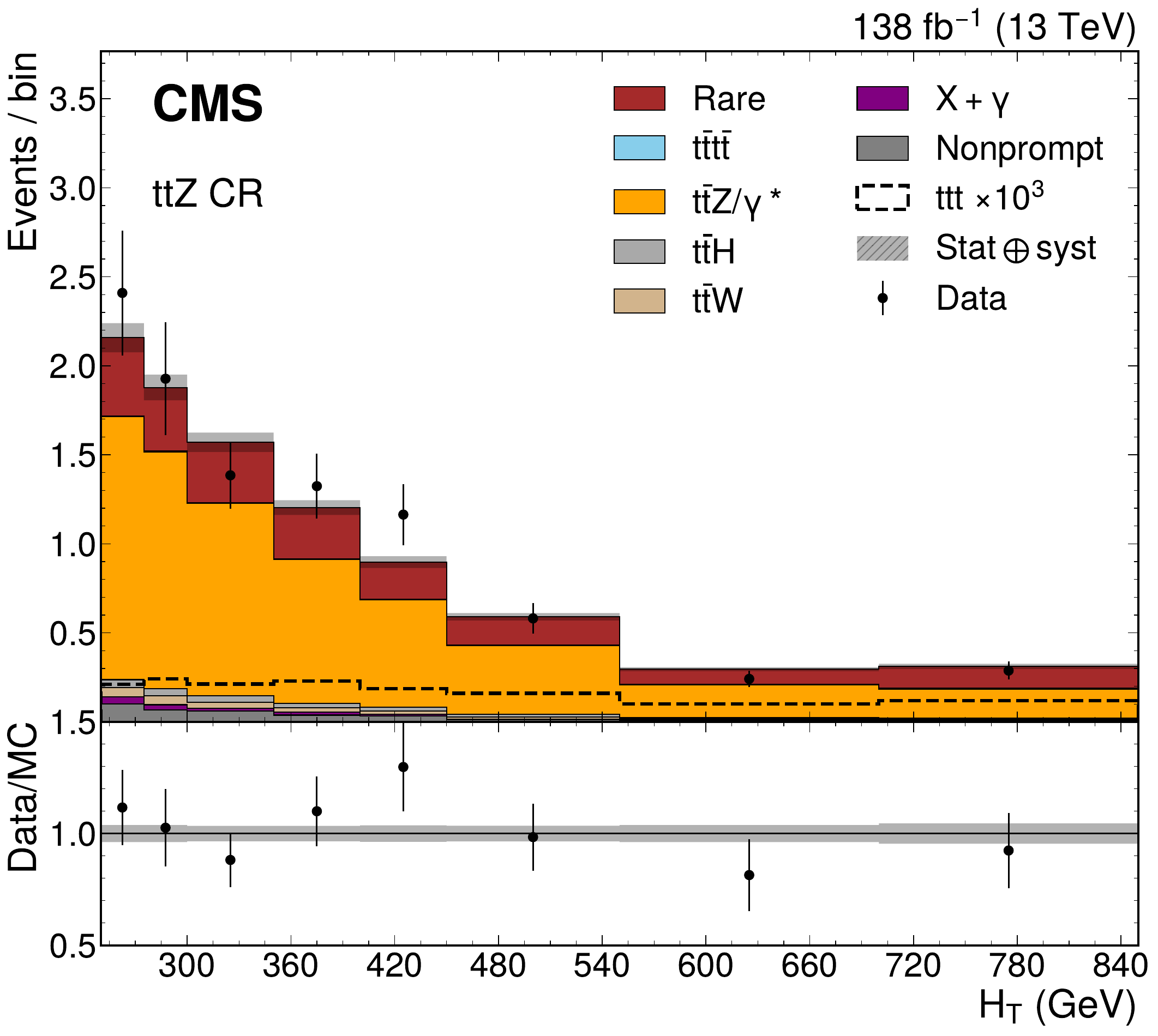}
 \caption{Distributions of the three top quark BDT score in the SSDL (upper left) and ML (upper right) regions, the four top quark BDT score in the four top quark CR (lower left), and \HT in the $\ttbar\PZ$ CR (lower right), after a signal-plus-background fit across all channels. The solid histograms for the simulated SM backgrounds, including the four top quark process, are stacked, while the three top quark signal distribution is overlaid. The gray shaded area in the upper and lower panels represents the total uncertainty in the sum of the SM backgrounds and signal. The data are represented by black markers with the vertical bar indicating the associated statistical uncertainty. The last bin contains overflow events. The lower panels show the ratio of data to the postfit SM background.}
 \label{fig: postfit-combined-ssdl}
\end{figure}

Distributions of the main discriminating variables for events in the SRs and CRs are shown in Figs.~\ref{fig: postfit-combined-sl} and~\ref{fig: postfit-combined-ssdl}, where the ABCDnn component in the SL distributions represents the data-driven estimate of the \ttbar, single top quark, QCD, and EW backgrounds. All distributions are shown after the signal-plus-background model has been fitted to data across all channels by negative-log-likelihood minimization using the CMS statistical analysis tool \textsc{Combine}~\cite{CMS:2024onh}, which is based on the \textsc{RooFit}~\cite{Verkerke:2003ir} and \textsc{RooStats}~\cite{Moneta:2010pm} frameworks. The SM predictions are statistically consistent with the observations.

The \ttt signal is extracted from a simultaneous fit to SRs and CRs for all channels, incorporating the experimental and theoretical uncertainties described in Section~\ref{section:uncertainties} as nuisance parameters. These parameters are treated as correlated between bins of the fitted distribution and between the different SRs and CRs within each channel for the same year of data taking. The sources common to all channels are also correlated across those.

\begin{figure}[!htbp]
  \centering
  \includegraphics[width=0.7\textwidth]{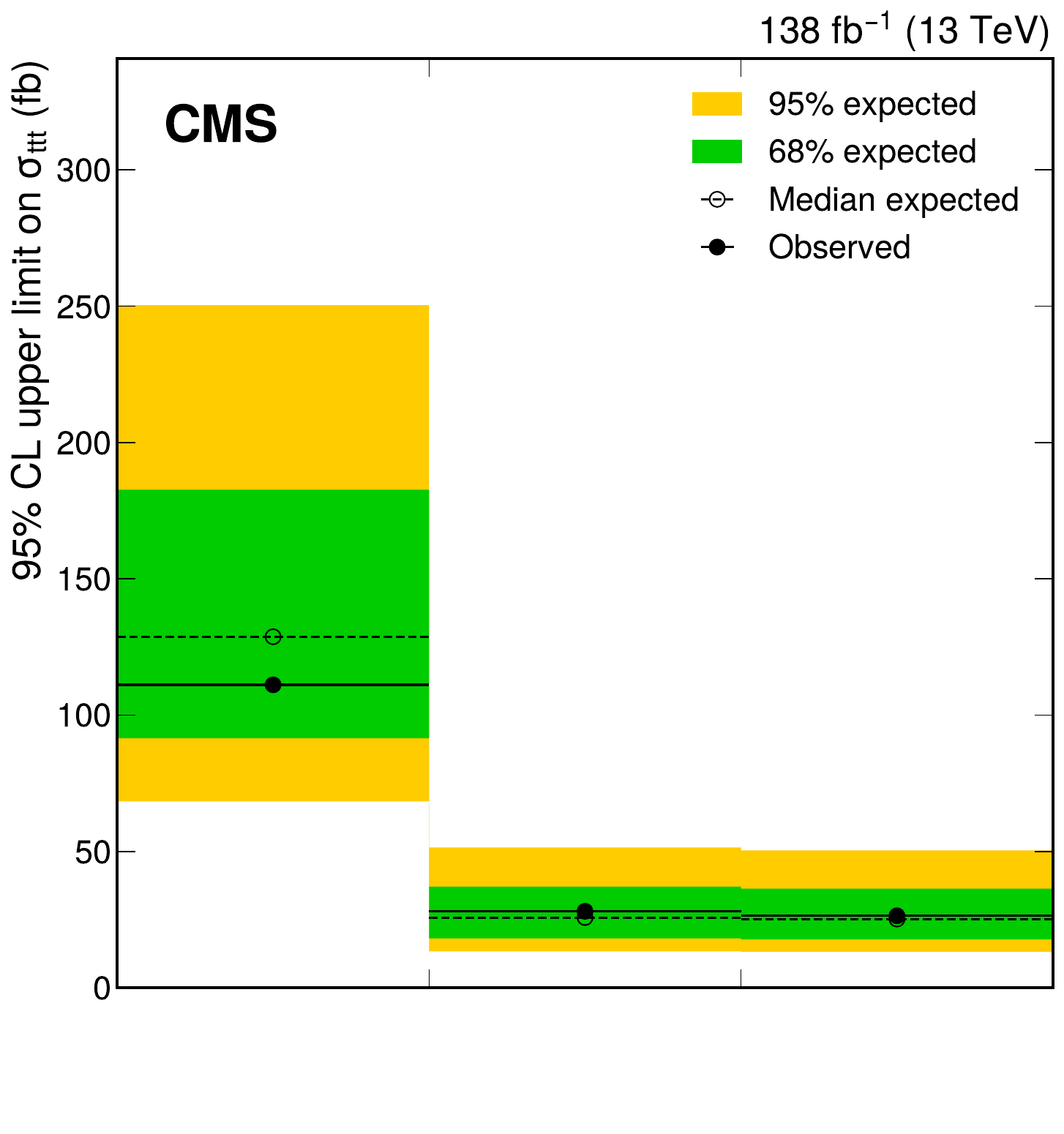}
  \caption{ Upper limits at 95\% \CL on $\sigma_{\ttt}$ for the SL channel, for the combined fit of the SSDL and ML channels, and for the overall combination of the three channels. The observed (expected) limits are shown as a solid (dashed) black line and the inner (green) band and the outer (yellow) band indicate the regions containing 68\% and 95\%, respectively, of the distribution of limits expected under the background-only hypothesis.}
  \label{fig: Limits}
\end{figure}

\begin{table}[!ht]
    \centering
    \topcaption{
      Observed and expected upper limits at 95\% \CL on $\sigma_{\ttt}$ for the SL channel, for the combined fit of the SSDL and ML channels, and for the overall combination of the three channels. The SM prediction, computed at NLO in QCD, is 2.05\fb.}
    \begin{tabular}{lcc}

                 & \multicolumn{2}{c}{95\% \CL upper limit [fb]} \\
        \cline{2-3}
        Channel  & Observed & Expected \\
        \hline
        SL       & 111 & 129 \\
        SSDL/ML  & 28  & 26  \\
        Combined & 26  & 25  \\
    \end{tabular}
    \label{tab:results_SL_SSDL_ML}
\end{table}

\begin{figure}[!ht]
  \centering
  \includegraphics[width=0.85\textwidth]{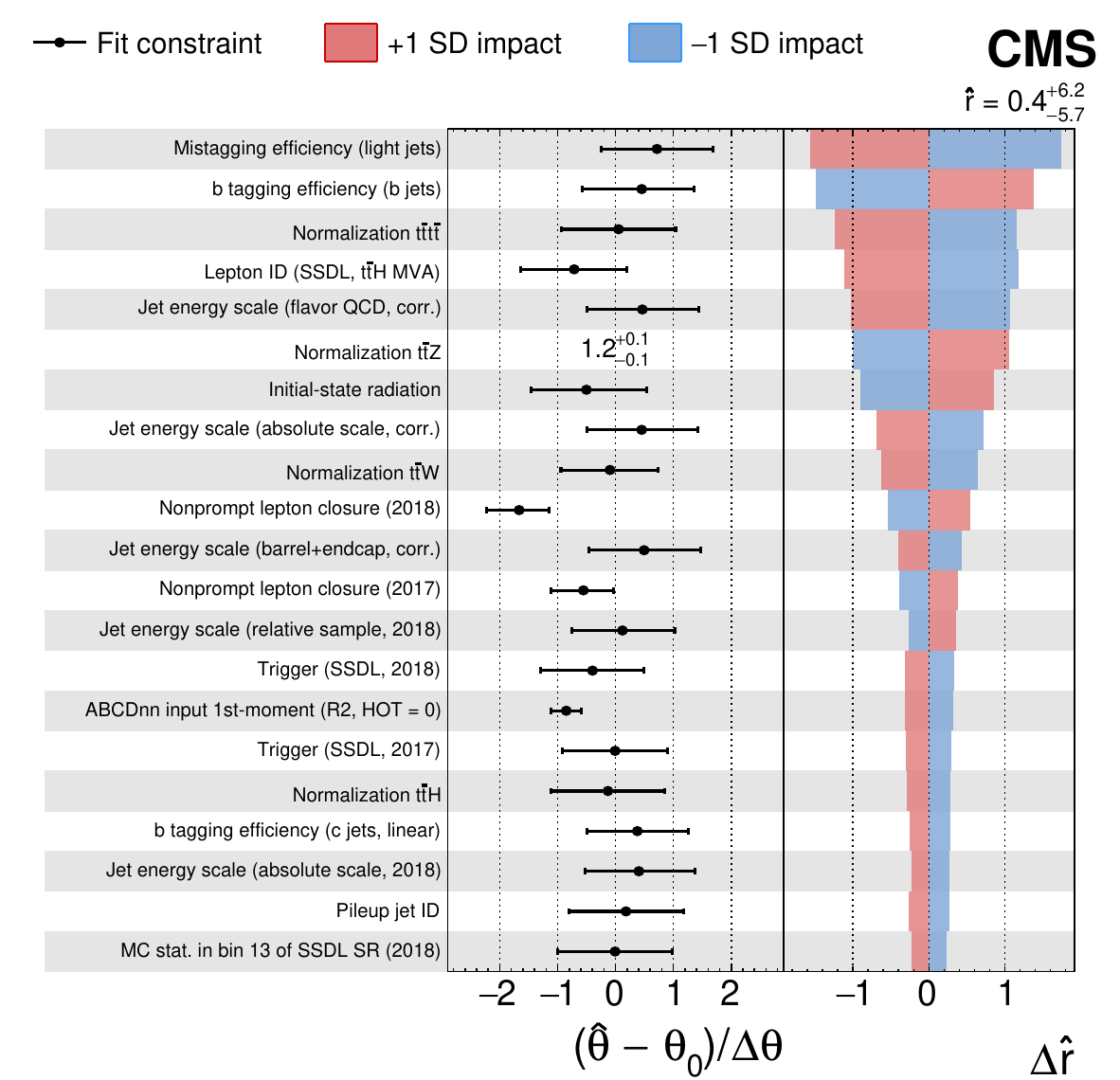}
  \caption{For the nuisance parameters $\theta$ (left column), the normalized shifts $(\hat{\theta}-\theta_{0})/\Delta\theta$ (middle column) and $\Delta\hat{r}$ (right column) are presented.
The normalized shift of each nuisance parameter is calculated from the $\hat{\theta}$ and $\theta_{0}$ values after and before the fit, respectively, and its uncertainty $\Delta\theta$ before the fit.
The impact $\Delta\hat{r}$ is computed varying the nuisance parameter $\theta$ by ${\pm}1$ standard deviation (SD) and evaluating the corresponding change in the \ttt signal strength $r$.}
  \label{fig:impacts}
\end{figure}

An upper limit at 95\% confidence level (\CL) is set on the \ttt production cross section $\sigma_{\ttt}$ using the modified frequentist \CLs criterion~\cite{Junk:1999kv,Read:2002}, with the profile likelihood ratio test statistic and asymptotic approximation~\cite{Cowan:2010js}.
The observed (expected) upper limit from the combination of the three channels is 26~(25)\unit{fb}. This result, together with the individual values for the SL channel and for the combined fit of the SSDL and ML channels, is presented in Table~\ref{tab:results_SL_SSDL_ML} and Fig.~\ref{fig: Limits}.
The results are currently limited by the statistical uncertainty. The 21 leading nuisance parameters in the fit are shown in Fig.~\ref{fig:impacts}.
The \tttt background is treated in the fit as a floating normalization parameter with a Gaussian prior corresponding to its SM cross section and theoretical uncertainty. As shown in Fig.~\ref{fig:impacts}, this normalization is among the leading nuisance parameters and its postfit value is consistent with the SM expectation. The dedicated \tttt CR constrains its normalization, while the \ttt signal strength is extracted mainly from the high-score tail of the \ttt BDT in the SSDL and ML signal regions, limiting the correlation between the two parameters in the fit.

\section{Summary}
\label{section:summary}
A search for standard model triple top quark production (\ttt) in proton-proton collisions at a center-of-mass energy of 13\TeV has been presented. The analysis was performed using data corresponding to an integrated luminosity of 138\fbinv recorded by the CMS experiment between 2016 and 2018. The first dedicated analysis of \ttt production at the LHC is presented. The final states were categorized by the number and charge of prompt electrons and muons, which can be produced from leptonic \PW boson decays. The single-lepton, same-sign dilepton, and multilepton final states were considered.

Several new strategies were introduced to mitigate the impact of the dominant or poorly modeled backgrounds, including the use of machine-learning methods for background estimations utilizing data in background-enriched control regions. Optimized multivariate methods were also employed to discriminate between the dominant backgrounds and the three top quark signal. An observed (expected) upper limit of 26~(25)\fb is set on the \ttt cross section at 95\% confidence level, approximately 13 (12) times the standard model prediction of 2.05\fb at next-to-leading order in quantum chromodynamics.

\begin{acknowledgments}
We congratulate our colleagues in the CERN accelerator departments for the excellent performance of the LHC and thank the technical and administrative staffs at CERN and at other CMS institutes for their contributions to the success of the CMS effort. In addition, we gratefully acknowledge the computing centers and personnel of the Worldwide LHC Computing Grid and other centers for delivering so effectively the computing infrastructure essential to our analyses. Finally, we acknowledge the enduring support for the construction and operation of the LHC, the CMS detector, and the supporting computing infrastructure provided by the following funding agencies: SC (Armenia), BMFWF and FWF (Austria); FNRS and FWO (Belgium); CNPq, CAPES, FAPERJ, FAPERGS, and FAPESP (Brazil); MES and BNSF (Bulgaria); CERN; CAS, MoST, and NSFC (China); MINCIENCIAS (Colombia); MSES and CSF (Croatia); RIF (Cyprus); SENESCYT (Ecuador); ERC PRG and PSG, TARISTU24-TK10 and MoER TK202 (Estonia); Academy of Finland, MEC, and HIP (Finland); CEA and CNRS/IN2P3 (France); SRNSF (Georgia); BMFTR, DFG, and HGF (Germany); GSRI (Greece); MATE and NKFIH (Hungary); DAE and DST (India); IPM (Iran); SFI (Ireland); INFN (Italy); MSIT and NRF (Republic of Korea); MES (Latvia); LMTLT (Lithuania); MOE and UM (Malaysia); BUAP, CINVESTAV, CONACYT, LNS, SEP, and UASLP-FAI (Mexico); MOS (Montenegro); MBIE (New Zealand); PAEC (Pakistan); MSHE, NSC, and NAWA (Poland); FCT (Portugal); MESTD (Serbia); MICIU/AEI, PCTI, Comunidad de Madrid, and Xunta de Galicia (Spain); MOSTR (Sri Lanka); Swiss Funding Agencies (Switzerland); NSTC (Taiwan); MHESI (Thailand); TUBITAK and TENMAK (T\"{u}rkiye); NASU (Ukraine); STFC (United Kingdom); DOE and NSF (USA).

\begin{sloppypar}
\setlength\emergencystretch{\hsize}
\hyphenation{Rachada-pisek} Individuals have received support from the Marie-Curie programme and the European Research Council and Horizon 2020 Grant, contract Nos.\ 675440, 724704, 752730, 758316, 765710, 824093, 101115353, 101002207, 101001205, and COST Action CA16108 (European Union); the Leventis Foundation; the Alfred P.\ Sloan Foundation; the Alexander von Humboldt Foundation; the Science Committee, project no. 22rl-037 (Armenia); the Fonds pour la Formation \`a la Recherche dans l'Industrie et dans l'Agriculture (FRIA) and Fonds voor Wetenschappelijk Onderzoek contract No. 1228724N (Belgium); the Beijing Municipal Science \& Technology Commission, No. Z191100007219010, the Fundamental Research Funds for the Central Universities, the Ministry of Science and Technology of China under Grant No. 2023YFA1605804, the Natural Science Foundation of China under Grant No. 12535004, and USTC Research Funds of the Double First-Class Initiative No.\ YD2030002017 (China); the Ministry of Education, Youth and Sports (MEYS) of the Czech Republic; the Shota Rustaveli National Science Foundation (Georgia); the Deutsche Forschungsgemeinschaft (DFG), among others, under Germany's Excellence Strategy -- EXC 2121 ``Quantum Universe" -- 390833306, and under project number 400140256 - GRK2497; the Hellenic Foundation for Research and Innovation (HFRI), Project Number 2288 (Greece); the Hungarian Academy of Sciences, the New National Excellence Program - \'UNKP, the NKFIH research grants K 131991, K 138136, K 143460, K 143477, K 147557, K 146913, K 146914, K 147048, TKP2021-NKTA-64, 2026-4.1.1-MISSZI\'{O}K-2026-00005 and 2025-1.1.5-NEMZ\_KI-2025-00004, and MATE KKP and KKPCs Research Excellence and Flagship Research Groups grants (Hungary); the Council of Science and Industrial Research, India; ICSC -- National Research Center for High Performance Computing, Big Data and Quantum Computing, FAIR -- Future Artificial Intelligence Research, funded by the NextGenerationEU program, and the Italian Ministry of University and Research (MUR) under Bando PRIN 2022 -- CUP I53C24002390006, PRIN PRIMULA 2022RBYK7T, and the ``Dipartimento di Eccellenza" program (2023-2027) at the Department of Physics of the University of Pisa (CUP I57G22000720004) (Italy); the Ministry of Science and Higher Education, project no. 2022/WK/14, and the National Science Center, contracts Opus 2021/41/B/ST2/01369, 2021/43/B/ST2/01552, 2023/49/B/ST2/03273, and the NAWA contract BPN/PPO/2021/1/00011 (Poland); the Funda\c{c}\~ao para a Ci\^encia e a Tecnologia (Portugal); the National Priorities Research Program by Qatar National Research Fund; MICIU/AEI/10.13039/501100011033, ERDF/EU, ``European Union NextGenerationEU/PRTR'', grants ``Excelencia Mar\'{\i}a de Maeztu'' CEX2025-001620-M and CEX2023-001318-M, projects PID2022-142604OB-C21, PID2022-139519OB-C21, PID2023-147706NB-I00, PID2023-148896NB-I00, PID2023-146983NB-I00, PID2023-147115NB-I00, PID2023-148418NB-C41, PID2023-148418NB-C42, PID2023-148418NB-C43, PID2023-148418NB-C44, PID2024-158190NB-C22, PID2025-175065OB-C21, PID2025-168758OB-I00, PCI2024-155040-2, PCI2024-155032-2, PCI2024-155030-2, PCI2024-155090-2, PCI2024-155026-2, RYC2021-033305-I, RYC2024-048719-I, RYC2024-048318-I, CNS2023-144781, CNS2024-154769, Comunidad de Madrid (grants 2023-T1/COM-29356 and 2022-T1/IND-23859), Plan de Ciencia, Tecnolog\'{\i}a e Innovaci\'on de Asturias, and Xunta de Galicia (CIGUS Network of Research Centers project ED431B 2026/17), Spain; the Chulalongkorn Academic into Its 2nd Century Project Advancement Project, the National Science, Research and Innovation Fund program IND\_FF\_68\_369\_2300\_097, and the Program Management Unit for Human Resources \& Institutional Development, Research and Innovation, grant B39G680009 (Thailand); the Eric \& Wendy Schmidt Fund for Strategic Innovation through the CERN Next Generation Triggers project under grant agreement number SIF-2023-004; the Kavli Foundation; the Nvidia Corporation; the SuperMicro Corporation; the Welch Foundation, contract C-1845; and the Weston Havens Foundation (USA).
\end{sloppypar}
\end{acknowledgments}\section*{Data availability} Release and preservation of data used by the CMS Collaboration as the basis for publications is guided by the  \href{https://doi.org/10.7483/OPENDATA.CMS.1BNU.8V1W}{CMS data preservation, re-use and open access policy}.

\bibliography{auto_generated} 

\cleardoublepage \appendix\section{The CMS Collaboration \label{app:collab}}\begin{sloppypar}\hyphenpenalty=5000\widowpenalty=500\clubpenalty=5000\cmsinstitute{Yerevan Physics Institute, Yerevan, Armenia}
{\tolerance=6000
A.~Gevorgyan\cmsorcid{0000-0003-2751-9489}, A.~Hayrapetyan, V.~Makarenko\cmsorcid{0000-0002-8406-8605}, A.~Tumasyan\cmsAuthorMark{1}\cmsorcid{0009-0000-0684-6742}
\par}
\cmsinstitute{Marietta Blau Institute for Particle Physics, Vienna, Austria}
{\tolerance=6000
W.~Adam\cmsorcid{0000-0001-9099-4341}, L.~Benato\cmsorcid{0000-0001-5135-7489}, T.~Bergauer\cmsorcid{0000-0002-5786-0293}, M.~Dragicevic\cmsorcid{0000-0003-1967-6783}, S.~Gundacker\cmsorcid{0000-0003-2087-3266}, A.K.~Guven\cmsorcid{0009-0004-5670-5138}, P.S.~Hussain\cmsorcid{0000-0002-4825-5278}, M.~Jeitler\cmsAuthorMark{2}\cmsorcid{0000-0002-5141-9560}, N.~Krammer\cmsorcid{0000-0002-0548-0985}, A.~Li\cmsorcid{0000-0002-4547-116X}, D.~Liko\cmsorcid{0000-0002-3380-473X}, M.~Matthewman, A.~Pfeiffer\cmsorcid{0000-0001-5328-448X}, J.~Schieck\cmsAuthorMark{2}\cmsorcid{0000-0002-1058-8093}, R.~Sch\"{o}fbeck\cmsAuthorMark{2}\cmsorcid{0000-0002-2332-8784}, M.~Shooshtari\cmsorcid{0009-0004-8882-4887}, M.~Sonawane\cmsorcid{0000-0003-0510-7010}, N.~Van~Den~Bossche\cmsorcid{0000-0003-2973-4991}, W.~Waltenberger\cmsorcid{0000-0002-6215-7228}, C.E.~Wulz\cmsAuthorMark{2}\cmsorcid{0000-0001-9226-5812}
% ...
\par}
$^{1}$Also at Yerevan State University, Yerevan, Armenia\\
$^{2}$Also at Technische Universit\"{a}t Wien, Vienna, Austria\\
% ...
\end{sloppypar}
\end{document}